\documentclass[letterpaper,journal]{IEEEtran}

\usepackage{amsmath,amsfonts,amssymb}
\usepackage{array}
\usepackage[caption=false,font=normalsize,labelfont=sf,textfont=sf]{subfig}
\usepackage{textcomp}
\usepackage{stfloats}
\usepackage{url}
\usepackage{verbatim}
\usepackage{graphicx}
\usepackage{cite}
\usepackage{bm}
\usepackage{booktabs}
\usepackage{multirow}
\usepackage{makecell}
\usepackage[table]{xcolor}
\usepackage[
    colorlinks=true,
    linkcolor=blue,
    citecolor=blue,
    urlcolor=blue
]{hyperref}

\newcommand{\etal}{\textit{et al.}}
\newcommand{\vect}[1]{\bm{#1}}
\newcommand{\cmark}{\ensuremath{\checkmark}}

\begin{document}

\title{Adaptive Semantic Token Communication for Image Transmission with Generative Completion}

\author{Zhiyuan~Xi,
        Kun~Zhu,~\IEEEmembership{Member,~IEEE,}
        and~Yuanyuan~Xu,~\IEEEmembership{Member,~IEEE}

\thanks{Z.Y. Xi and K. Zhu are with the College of Computer Science and Technology, Nanjing University of Aeronautics and Astronautics, Nanjing 210016, China (e-mail: \{xizhiyuan, zhukun\}@nuaa.edu.cn). The authors are also with Collaborative Innovation Center of Novel Software Technology and Industrialization.}
\thanks{Y.Y. Xu is with the College of Computer and Information, Hohai University, Nanjing 211100, China (e-mail: yuanyuan\_xu@hhu.edu.cn).}
}

\maketitle

\begin{abstract}
Semantic communication enables efficient image transmission over resource-constrained wireless links by prioritizing information that is important for reconstruction. Existing discrete methods for semantic communication typically encode each image as a fixed-size two-dimensional discrete token grid. Such spatially coupled grids provide no explicit semantic ordering. Thus, token errors or losses can significantly degrade reconstruction quality. Moreover, reconstruction-only training tends to emphasize local textures rather than global semantics. Alternatively, cross-modal generative methods can work at extremely low rates, but the modality conversion may reduce fidelity to the source image.
To address these limitations, we propose Semantic Token Adaptive Communication (STAC). STAC encodes each image into a one-dimensional sequence of discrete tokens. DINOv2-aligned supervision and random tail-token dropping encourage early tokens to retain global semantics, while later tokens refine local details. A lightweight selector determines the number of transmitted tokens from the image content and available channel payload. When only a few tokens can be transmitted, a conditional variational flow-matching model completes the missing tokens in the shared codebook space using the received tokens as conditioning evidence, without cross-modal conversion. Experiments on ImageNet show that, in the most extreme setting, STAC transmits only two tokens, corresponding to a 3-byte source-token payload, and achieves a PSNR of 22.28~dB, a 7.29~dB gain over direct decoding. It also outperforms One-D-Piece by 6.63~dB at eight tokens.
\end{abstract}

\section{Introduction}
\label{sec:introduction}
\IEEEPARstart{S}{emantic} communication offers a new paradigm for wireless systems: rather than treating every source bit as equally important, it seeks to convey the meaning that matters for reconstruction or downstream tasks under limited communication resources~\cite{deepjscc2019, guo2024survey}. This principle is particularly compelling for visual sources, whose semantic content is unevenly distributed across global structure, object identity, and fine-grained texture. When the available payload cannot carry a faithful copy of every pixel, preserving object identity and scene layout is often far more valuable than allocating the same budget uniformly and recovering neither structure nor detail. Such a semantics-aware treatment is increasingly important for mobile and edge-intelligence applications, including autonomous driving, augmented reality, remote sensing, and Internet of Things monitoring, where visual data must be exchanged under stringent latency and bandwidth constraints.

\begin{figure}[!b]
\centering
\includegraphics[width=\columnwidth]{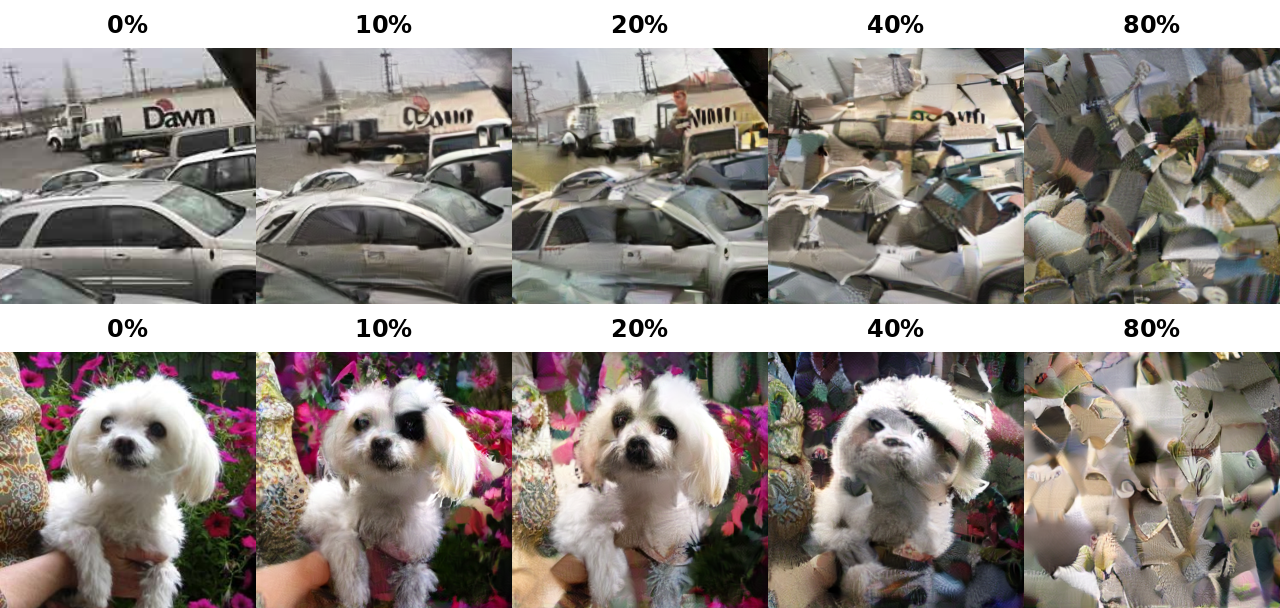}
\caption{Effect of randomly replacing tokens in a two-dimensional visual token grid. Each row shows one image reconstructed after replacing $0\%$, $10\%$, $20\%$, $40\%$, and $80\%$ of its tokens, respectively. Reconstruction quality degrades rapidly as token errors accumulate, illustrating the sensitivity of spatial token grids to partial corruption.}
\label{fig:token_replacement}
\end{figure}

Existing semantic image transmission methods can be broadly categorized by their transmitted representation: continuous channel symbols or discrete codebook tokens~\cite{deepjscc2019, swinjscc2025, deepjscc_mimo2024, masked_vqvae2023, d2jscc2025, sqgan2026}. Discrete tokens allow Transformer-based generative models to explicitly capture dependencies among tokens. Such context modeling makes it possible to transmit only contextually informative tokens and to infer omitted or corrupted tokens from the received context. Qiao \etal~\cite{qiao2025token} formalized this principle as token communications, which treats tokens as universal semantic units and leverages cross-modal context for semantic compression and recovery. For image transmission, however, existing discrete methods commonly arrange features as a two-dimensional token grid. Such grids provide no explicit semantic order, so partial transmission or token errors can disrupt global consistency and sharply degrade reconstruction quality, as illustrated in Fig.~\ref{fig:token_replacement}. Moreover, reconstruction-only training tends to favor local textures and other low-level details over global semantics. To achieve more aggressive compression at extremely low rates, generative models have been introduced into semantic communication by exploiting learned image priors. These approaches commonly convert the image into text or a semantic map and use a conditional generator at the receiver~\cite{jiang2025visual, language_diffusion_image2024, diffusion_beyond_bits2026}. However, such cross-modal conversion can reduce the consistency between the reconstruction and the source image, particularly in source-specific appearance, spatial structure, and fine details.

To address these limitations, we propose \textbf{STAC} (Semantic Token Adaptive Communication). Firstly, STAC represents each image as a one-dimensional sequence of discrete tokens, rather than a coupled two-dimensional grid. A constraint from a pretrained DINOv2 model encourages semantic importance to concentrate toward the beginning of the sequence, so that a leading portion, referred to as a token prefix, retains useful global content. Secondly, a lightweight selector adaptively chooses the number of transmitted tokens according to both image content and the available channel payload. Thirdly, when poor channel conditions permit only a very short prefix, a conditional variational flow-matching generator completes the untransmitted tokens directly in the shared codebook space, without cross-modal conversion. Conditioned on the received tokens, it helps preserve source-specific structure and appearance. In the most aggressive setting, STAC transmits only two tokens, corresponding to a 3-byte source-token payload and a source compression ratio of $65{,}536{:}1$.

The main contributions of this paper are summarized as follows.

\begin{itemize}
\item \textbf{We propose DINOv2-aligned semantic encoding with random tail-token dropping, which concentrates high-level semantics in early tokens and thereby enables decoding from variable-length prefixes.}

\item \textbf{We propose a content-aware token selector that predicts the prefix--quality curve and combines content demand with available channel payload, thereby adapting the transmitted token count to both factors.}

\item \textbf{To address missing visual details under extreme compression, we propose a prefix-conditioned variational flow-matching module that uses received tokens as source evidence and generates only the missing tail in the shared codebook space.}
\end{itemize}

The remainder of this paper is organized as follows. Section~\ref{sec:related} reviews related work and Section~\ref{sec:preliminary} provides preliminaries. Section~\ref{sec:system} presents the system model and Section~\ref{sec:method} details the proposed method. Section~\ref{sec:experiments} reports experimental results, Section~\ref{sec:discussion} discusses limitations, and Section~\ref{sec:conclusion} concludes the paper.

\section{Related Work}
\label{sec:related}

\subsection{Semantic Communication for Image Transmission}
Semantic communication aims to transmit the meaning of source data rather than exact bit representations~\cite{guo2024survey}. Table~\ref{tab:related_summary} compares representative methods along the differentiating capabilities most relevant to resource-constrained semantic image transmission: representation type, adaptive transmission, extreme-low-rate reconstruction, generative reconstruction, and source fidelity.

\begin{table*}[!t]
\caption{Capability Comparison of Semantic Communication Methods for Image Transmission. A \cmark\ indicates that the method explicitly provides the corresponding capability. Gen.: generative. Rate/channel adaptation denotes explicit adaptation to changing transmission rates, bandwidths, or channel conditions. Source fidelity denotes that source-image visual features beyond a text or semantic-map description explicitly condition reconstruction.}
\label{tab:related_summary}
\centering
\footnotesize
\setlength{\tabcolsep}{2pt}
\renewcommand{\arraystretch}{1.15}
\begin{tabular}{>{\raggedright\arraybackslash}m{0.12\textwidth}|>{\raggedright\arraybackslash}m{0.19\textwidth}|>{\centering\arraybackslash}m{0.07\textwidth}|>{\centering\arraybackslash}m{0.085\textwidth}|>{\centering\arraybackslash}m{0.07\textwidth}|>{\centering\arraybackslash}m{0.07\textwidth}|>{\centering\arraybackslash}m{0.08\textwidth}|>{\raggedright\arraybackslash}m{0.23\textwidth}}
\toprule
\textbf{Paradigm} & \textbf{Representative work} & \makecell[c]{\textbf{Discrete}\\\textbf{tokens}} & \makecell[c]{\scriptsize\textbf{Rate/channel}\\\textbf{adaptation}} & \makecell[c]{\textbf{Ultra-low}\\\textbf{rate}} & \makecell[c]{\textbf{Gen.}\\\textbf{recon.}} & \makecell[c]{\textbf{Source}\\\textbf{fidelity}} & \textbf{Key technique} \\
\midrule
\multirow{4}{*}{\makecell[c]{Continuous\\JSCC}}
& DeepJSCC~\cite{deepjscc2019} & -- & -- & -- & -- & \cmark & CNN autoencoder JSCC \\
& SwinJSCC~\cite{swinjscc2025} & -- & \cmark & -- & -- & \cmark & Swin Transformer JSCC \\
& DeepJSCC-MIMO~\cite{deepjscc_mimo2024} & -- & \cmark & -- & -- & \cmark & ViT-based MIMO JSCC \\
& MambaJSCC~\cite{mambajscc2026} & -- & \cmark & -- & -- & \cmark & State-space-model JSCC \\
\midrule
\multirow{3}{*}{\makecell[c]{Discrete\\tokens}}
& Masked VQ-VAE~\cite{masked_vqvae2023} & \cmark & -- & -- & -- & \cmark & VQ codebook + feature-importance masking \\
& D2-JSCC~\cite{d2jscc2025} & \cmark & -- & -- & -- & \cmark & Quantized features + digital coding \\
& SQ-GAN~\cite{sqgan2026} & \cmark & -- & -- & -- & \cmark & Masked VQ-GAN \\
\midrule
\multirow{4}{*}{\makecell[c]{Cross-modal\\generative}}
& VLM-CSC~\cite{jiang2025visual} & -- & -- & \cmark & \cmark & -- & Image-to-text + VLM recovery \\
& Language-oriented SC~\cite{language_diffusion_image2024} & -- & -- & \cmark & \cmark & -- & Image-to-text + latent diffusion \\
& Text--latent SC~\cite{language_latent_image2024} & -- & -- & \cmark & \cmark & \cmark & Text + image latent + diffusion \\
& LDSeCom~\cite{ldsecom2026} & -- & -- & \cmark & \cmark & -- & Segmentation map + diffusion \\
\midrule
\rowcolor{gray!15}
\textbf{Ours} & \textbf{STAC} & \textbf{\cmark} & \textbf{\cmark} & \textbf{\cmark} & \textbf{\cmark} & \textbf{\cmark} & \textbf{Ordered 1D tokens + adaptive selector + conditional completion} \\
\bottomrule
\end{tabular}
\end{table*}

\subsubsection{Continuous Feature-Based Methods}
The seminal work by Bourtsoulatze \etal~\cite{deepjscc2019} introduced DeepJSCC, which learns end-to-end mappings from source images to continuous channel symbols, achieving graceful degradation under varying channel conditions. Subsequent works have improved this framework along multiple axes: SwinJSCC~\cite{swinjscc2025} replaces CNN encoders with Swin Transformers and adapts to varying channel conditions and transmission rates; DeepJSCC-MIMO~\cite{deepjscc_mimo2024} extends the framework to MIMO channels with adaptation to channel and antenna configurations; bandwidth-agile variants~\cite{deepjscc_1pp2023, bandwidth_agile2021} enable rate adaptation across bandwidth ratios without retraining; and MambaJSCC~\cite{mambajscc2026} explores state-space models as efficient alternatives to Transformers.

\subsubsection{Discrete Token-Based Methods}
Recent works have also adopted discrete tokenization. Hu \etal~\cite{masked_vqvae2023} proposed a masked VQ-VAE codebook framework with a feature importance module and adversarial training for robustness to semantic noise. D2-JSCC~\cite{d2jscc2025} quantizes semantic features into discrete symbols for standard digital modulation and channel coding. SQ-GAN~\cite{sqgan2026} integrates masked vector quantization with generative adversarial training. Beyond image transmission, token communication has been formulated as a large-model-driven, cross-modal, and context-aware semantic-communication framework~\cite{qiao2025token}. For point-cloud sources, subsequent work treats discrete tokens as fundamental transmission units and jointly optimizes semantic-channel coding and modulation~\cite{token_comm2026}. In task-oriented edge inference, adaptive token frameworks~\cite{adaptive_token_comm2026} select and transmit task-relevant tokens under dynamic resource constraints.

\subsubsection{Cross-Modal Generative Methods}
Cross-modal generative methods push compression toward its extreme by first transforming an image into a different semantic modality, such as a text description, a semantic map, or a joint text--embedding representation, and then reconstructing or generating an image from that representation at the receiver. Jiang \etal~\cite{jiang2025visual} use a vision-language-model-based cross-modal knowledge base to extract high-density textual semantics from the source image and reconstruct the image at the receiver. Wei \etal~\cite{language_diffusion_image2024} likewise convert the source image into text and synthesize the received image with a fine-tuned text-to-image diffusion model. To alleviate the appearance information lost by text-only descriptions, Cicchetti \etal~\cite{language_latent_image2024} transmit both text and a compressed image embedding, which jointly condition a latent diffusion decoder. Huynh-The \etal~\cite{ldsecom2026} similarly compress semantic maps and use an adaptive-feature-modulated diffusion receiver for reconstruction.
These methods can achieve meaningful visual content at extremely low rates. However, conversion into text or semantic maps may weaken source-specific appearance and fine spatial details; transmitting an additional appearance embedding can partially alleviate this loss, but increases the payload~\cite{language_latent_image2024}.

STAC belongs to the discrete token-based category and uses variable-length tokens with adaptive rate control. At the receiver, it employs two decoding branches: under ordinary token budgets, the image decoder reconstructs directly from the received tokens; under an extremely tight budget, a generative branch completes only the missing tail, using the received tokens as source evidence. This design preserves faithful reconstruction whenever sufficient tokens are available while enabling plausible, source-grounded reconstruction in the extreme low-rate regime.

\subsection{Image Tokenization and Discrete Representation}
Discrete image tokenization has gained significant attention with the success of VQ-VAE~\cite{vq_vae2017}. VQGAN~\cite{vqgan2021} extends this framework with perceptual and adversarial losses for high-quality reconstruction, while finite scalar quantization~\cite{fsq2024} simplifies the codebook learning process. More recent works have explored compact tokenization: TiTok~\cite{titok2024} compresses images into 32 one-dimensional tokens, while SEED~\cite{seed_tokenizer2024} produces semantic tokens compatible with language models. One-D-Piece~\cite{one_d_piece2025} introduces variable-length tokenization through Tail Token Drop, enabling quality-controllable compression with 1 to 256 tokens. Content-adaptive tokenization has emerged as a new direction: CAT~\cite{cat_tokenizer2025} adaptively allocates token counts based on image complexity, and single-pass adaptive tokenization~\cite{single_pass_tokenizer2025} predicts an image-specific token count in one forward pass using an approximate minimum-description-length criterion.

Inspired by the variable-length representation of One-D-Piece, STAC introduces DINOv2-aligned semantic ordering and adaptive rate control for semantic image communication. It produces semantically ordered one-dimensional token sequences whose transmitted length adapts to both image content and channel resources.

\subsection{Generative Image Reconstruction}
Generative models have shown strong performance in image reconstruction tasks. Diffusion-based approaches have been widely adopted for image restoration: SR3~\cite{sr3_2023} demonstrates high-fidelity super-resolution through iterative denoising, and conditional diffusion models have been extended to various inverse problems. In the discrete token space, MaskGIT~\cite{maskgit2022} generates images through iterative masked token prediction, while VQ-Diffusion~\cite{vqdiffusion2022} introduces a diffusion process directly over codebook indices. Discrete diffusion models for categorical and language-token domains~\cite{d3pm2021, mdlm2024, sedd2024} further extend continuous diffusion to discrete state spaces, enabling principled generation over categorical variables. Flow matching~\cite{flow_matching2023} provides an alternative continuous transport framework, and Purrception~\cite{purrception2026} adapts it to vector-quantized image generation, combining continuous transport dynamics with discrete categorical supervision.

In this work, we leverage Purrception's framework for generative detail reconstruction. Unlike standard generation tasks, our approach conditions on the semantically rich early tokens and generates only the missing tail, effectively serving as a source-conditioned semantic completion mechanism.

\section{Preliminaries}
\label{sec:preliminary}

STAC operates on vector-quantized image tokens. We first define this representation, then outline autoregressive and MaskGIT tail-completion baselines, and finally introduce the flow-matching formulation used by our conditional generator.

\subsection{Vector Quantization and Discrete Image Tokenization}
\label{sec:prelim_vq}

Discrete image tokenization represents images as sequences of codebook indices via vector quantization~\cite{vq_vae2017}. Given an encoder that maps an image $\vect{x}$ to continuous latents $\vect{h} \in \mathbb{R}^{N \times d}$, a learned codebook $\mathcal{C} \subset \mathbb{R}^d$ quantizes each latent vector to its nearest entry:
\begin{equation}
\label{eq:vq}
\hat{\vect{h}}_i = \arg\min_{\vect{e} \in \mathcal{C}} \|\vect{h}_i - \vect{e}\|_2, \quad i = 1, \ldots, N,
\end{equation}
Equation~\eqref{eq:vq} produces the discrete token sequence $\vect{t} = [t_1, \ldots, t_N]$, where $t_i \in \{1, \ldots, |\mathcal{C}|\}$. The non-differentiable $\arg\min$ is handled via the straight-through estimator during training.

\subsection{Autoregressive and Masked Token Generation}
\label{sec:prelim_token_gen}

Both autoregressive generation and masked token modeling can complete a discrete image-token sequence from a received prefix. Given known tokens $\vect{t}_{1:K}$, an autoregressive model factorizes the conditional distribution of the unknown tail as
\begin{equation}
\label{eq:ar_factorization}
p(\vect{t}_{K+1:N}\mid\vect{t}_{1:K})
=\prod_{i=K+1}^{N}p(t_i\mid\vect{t}_{1:i-1}),
\end{equation}
In Eq.~\eqref{eq:ar_factorization}, each tail token is predicted sequentially from the received prefix and the previously generated tokens.

MaskGIT~\cite{maskgit2022} uses bidirectional masked-token prediction. At refinement iteration $r$, let $\mathcal{V}^{(r)}$ and $\mathcal{M}^{(r)}$ denote the visible and masked token positions, respectively. The model predicts all masked positions in parallel:
\begin{equation}
\label{eq:maskgit_prediction}
p_\theta\bigl(t_i \mid \vect{t}_{\mathcal{V}^{(r)}}\bigr),
\qquad i \in \mathcal{M}^{(r)}.
\end{equation}
The parallel prediction in Eq.~\eqref{eq:maskgit_prediction} retains the most confident tokens as visible positions and masks the remaining positions for the next iteration. For conditional tail completion, the received prefix remains visible throughout this iterative process.

\subsection{Flow Matching and Its Variational Extension}
\label{sec:prelim_fm}

Flow matching~\cite{flow_matching2023} learns a velocity field $\vect{v}_\varphi$ that transports samples from a prior $p_0$ to a target distribution $p_1$. Given $\vect{x}_0 \sim p_0$ and $\vect{x}_1 \sim p_1$, the interpolation path is $\vect{x}_s=(1-s)\vect{x}_0+s\vect{x}_1$, where $s\in[0,1]$. The velocity field is trained by
\begin{equation}
\label{eq:flow_matching}
\mathcal{L}_{\text{FM}} = \mathbb{E}_{s, \vect{x}_0, \vect{x}_1} \big[\|\vect{v}_\varphi(\vect{x}_s, s) - (\vect{x}_1 - \vect{x}_0)\|_2^2\big].
\end{equation}
The objective in Eq.~\eqref{eq:flow_matching} trains the velocity field. At sampling time, the generated sample follows $d\vect{x}_s/ds=\vect{v}_\varphi(\vect{x}_s,s)$ from $s=0$ to $s=1$.

For vector-quantized image tokens, Purrception~\cite{purrception2026} applies variational flow matching in the continuous codebook embedding space. It learns a categorical posterior over codebook indices and converts the posterior mean embedding into a continuous velocity field. This combines categorical endpoint supervision with parallel continuous transport of the unknown token positions.

\section{System Model}
\label{sec:system}

\subsection{Problem Formulation}
\label{sec:problem}

Given an input image $\vect{x}$, an available information-bit payload $B_{\rm ch}$, and a target quality $Q_{\rm tar}$, STAC maps the image to an ordered discrete token sequence, predicts its prefix-quality curve, and selects a transmission prefix. The selected prefix is serialized, channel-coded, modulated, and transmitted over the wireless link. This token-selection process is written in Eq.~\eqref{eq:system_token_selection} as
\begin{equation}
\label{eq:system_token_selection}
\begin{aligned}
\vect{t}&=E_\theta(\vect{x})=[t_1,\ldots,t_N],\\
\hat{\vect{q}}&=\sigma\!\left(\mathcal{S}_\phi(\vect{f}(\vect{x}))\right),\\
K&=\Gamma(\hat{\vect{q}},B_{\rm ch},Q_{\rm tar}).
\end{aligned}
\end{equation}
Here, $E_\theta$ is the encoder, $\mathcal{S}_\phi$ is the content-dependent quality-curve regressor, and $\Gamma$ is the explicit budget rule defined in Section~\ref{sec:selector}.

After channel decoding, the receiver reconstructs the image in one of two modes, as defined in Eq.~\eqref{eq:system_reconstruction}:
\begin{equation}
\label{eq:system_reconstruction}
\hat{\vect{x}}=
\begin{cases}
D_\psi(\hat{\vect{t}}_{1:K}), & \text{direct decoding},\\
D_\psi\!\left(G_\omega(\hat{\vect{t}}_{1:K},\vect{m})\right), & \text{generative completion},
\end{cases}
\end{equation}
where $D_\psi$ is the image decoder and $G_\omega$ completes the untransmitted tail in the shared codebook space under a tight token budget. This formulation allows STAC to trade transmitted token count against reconstruction fidelity while retaining a digital, variable-length representation.

\subsection{Channel Model}
\label{sec:channel}

For a transmission interval $T_{\rm tx}$, channel bandwidth $W_{\rm ch}$, and received SNR $\gamma$, the link-adaptation layer supplies a net spectral efficiency $\eta(\gamma)$ in bit/s/Hz. The available information-bit payload is therefore given by Eq.~\eqref{eq:channel_payload}:
\begin{equation}
\label{eq:channel_payload}
B_{\rm ch}=\left\lfloor T_{\rm tx}W_{\rm ch}\eta(\gamma)\right\rfloor,
\end{equation}
where $\eta(\gamma)$ accounts for the selected modulation order, channel-code rate, and fixed protocol overhead. Thus, $B_{\rm ch}$ captures the joint effect of channel quality and bandwidth on the token budget. For a selected token prefix, the transmitter serializes $\vect{t}_{1:K}$ into a bitstream $\vect{b}=\operatorname{ser}(\vect{t}_{1:K})$. It then applies conventional channel encoding and modulation. The corresponding digital receiver performs demodulation and channel decoding, which can be written in Eq.~\eqref{eq:digital_channel} as
\begin{equation}
\label{eq:digital_channel}
\hat{\vect{b}}=\mathcal{D}_{\rm ch}\!\left(\mathcal{H}\!\left(\mathcal{E}_{\rm ch}(\vect{b})\right)\right),
\end{equation}
where $\mathcal{E}_{\rm ch}$ and $\mathcal{D}_{\rm ch}$ denote the encoding/modulation and demodulation/decoding operations, respectively, and $\mathcal{H}$ denotes the digital channel. The recovered bitstream is deserialized into $\hat{\vect{t}}_{1:K}$ and passed to the reconstruction module.

Table~\ref{tab:notation} summarizes the key notation used throughout this paper.

\begin{table}[!t]
\caption{Summary of Key Notation}
\label{tab:notation}
\centering
\small
\begin{tabular}{l|l}
\toprule
\textbf{Symbol} & \textbf{Definition} \\
\midrule
$\vect{x}$ & Input image, $\vect{x} \in \mathbb{R}^{H \times W \times 3}$ \\
$\vect{t}$ & Discrete token sequence, $\vect{t} = [t_1, \ldots, t_N]$ \\
$N$ & Total token sequence length (default: 256) \\
$\mathcal{C}$ & Encoder codebook, $|\mathcal{C}|$ entries (default: 4096) \\
$b_{\rm tok}$ & Bits per token index, $b_{\rm tok} = \lceil\log_2|\mathcal{C}|\rceil$ \\
$K$ & Number of tokens actually transmitted \\
$K_{\rm req}$ & Content-required token budget for target quality \\
$K_{\rm ch}$ & Payload-imposed token upper bound \\
$Q_{\rm tar}$ & Target reconstruction quality threshold \\
$B_{\rm ch}$ & Available information-bit payload \\
$T_{\rm tx}, W_{\rm ch}$ & Transmission interval and channel bandwidth \\
$\gamma,\eta(\gamma)$ & Received SNR and net spectral efficiency \\
$\mathcal{K}$ & Candidate prefix-length set \\
$\vect{q},\hat{\vect{q}}$ & Target and predicted prefix-quality curves \\
$\vect{b}$ & Serialized token bitstream \\
$\mathcal{E}_{\rm ch}$ & Channel encoding and modulation \\
$\mathcal{D}_{\rm ch}$ & Channel demodulation and decoding \\
$\mathcal{H}$ & Digital channel mapping \\
$E_\theta$ & Semantic encoder and quantizer \\
$D_\psi$ & Image decoder (frozen at inference) \\
$\mathcal{S}_\phi$ & Prefix-quality curve regressor \\
$\Gamma$ & Explicit token-budget decision rule \\
$G_\omega$ & Conditional token generator \\
$\vect{m}$ & Known-position mask, $m_i=1$ for received tokens \\
$\vect{f}(\vect{x})$ & Image-complexity descriptor \\
\bottomrule
\end{tabular}
\end{table}

\section{Proposed Method}
\label{sec:method}

\begin{figure*}[!t]
\centering
\noindent\includegraphics[width=\textwidth]{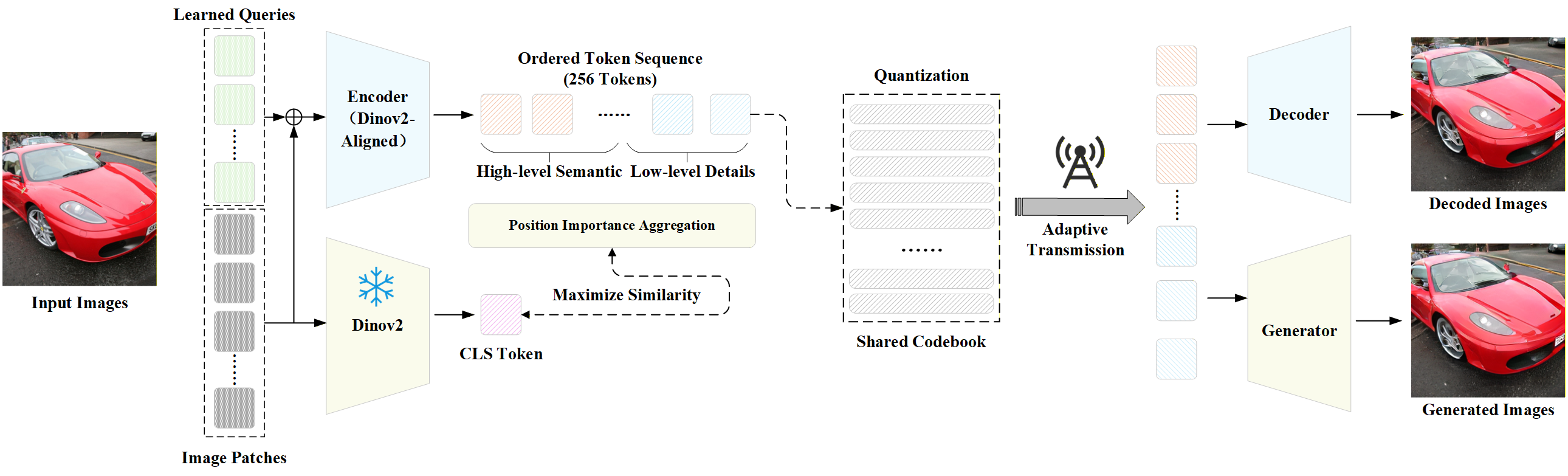}
\caption{Overall architecture of STAC. Learned queries and a DINOv2-aligned encoder produce a semantically ordered token sequence, which is quantized with a shared codebook. A content-aware selector chooses a transmit prefix under the available channel payload. The receiver directly decodes a sufficiently long prefix (upper branch) or invokes a DiT-based variational flow-matching generator under an extreme token budget (lower branch).}
\label{fig:system}
\end{figure*}

Figure~\ref{fig:system} presents the complete STAC design, which combines semantic encoding, content- and channel-aware prefix selection, and conditional tail completion. At the transmitter, learned queries and a trainable DINOv2-aligned encoder map the input image $\vect{x}$ to an ordered sequence of $N$ discrete tokens. In parallel, a frozen DINOv2 branch extracts a global CLS feature from the image patches. Position-importance aggregation pools the early encoder tokens and aligns them with this feature, concentrating high-level semantics at the beginning of the sequence. The resulting latents are quantized with a shared codebook, so early tokens convey global content whereas later tokens refine local details.

Before transmission, the selector predicts the reconstruction quality of candidate prefixes and combines this image-dependent estimate with the available channel payload to choose $K$. Only the prefix $\vect{t}_{1:K}$ is transmitted. Thus, changing channel conditions changes the prefix length through an explicit decision rule, without retraining the encoder or receiver.

The two receiver branches in Fig.~\ref{fig:system} correspond to different token budgets. With a sufficiently long recovered prefix, the upper branch directly decodes the received codebook tokens. With a very short prefix, the lower branch invokes conditional generative reconstruction from the received prefix. As detailed in Section~\ref{sec:gen_recon}, this module uses variational flow matching to complete the untransmitted tail in the shared codebook space before image decoding. The received prefix remains fixed as source evidence throughout completion, which avoids cross-modal conversion and helps preserve source-specific structure and appearance. The following subsections detail these modules in the same left-to-right order as the figure.

\subsection{DINOv2-Aligned Semantic Ordering}
\label{sec:dino_align}

The first step is to make the number of transmitted tokens meaningful: shorter transmissions should retain the most useful semantic content. We therefore combine random tail-token dropping, which trains the decoder to operate at multiple token counts, with DINOv2 supervision, which explicitly assigns greater semantic responsibility to early token positions.

\subsubsection{Prefix-Decodable Encoding}

Our encoder follows the one-dimensional variable-length design of One-D-Piece~\cite{one_d_piece2025}. For an image $\vect{x}$, the encoder produces pre-quantization latents $\vect{h}=[\vect{h}_1,\ldots,\vect{h}_N]\in\mathbb{R}^{N\times d}$, which are quantized to codebook indices $\vect{t}=[t_1,\ldots,t_N]$. A useful communication representation must support direct decoding from any short prefix rather than only from the complete sequence.

We enforce this property with Tail Token Drop. For every training sample, a retained length $K_{\rm tr}$ is drawn and only the first $K_{\rm tr}$ quantized tokens are supplied to the decoder:
\begin{equation}
\label{eq:tail_drop}
K_{\rm tr}\sim\mathcal{U}\{1,\ldots,N\},\qquad
\hat{\vect{x}}_{K_{\rm tr}}=D_\psi(\vect{t}_{1:K_{\rm tr}}).
\end{equation}
Equation~\eqref{eq:tail_drop} defines the Tail Token Drop sampling and decoding rule. The resulting prefix reconstruction loss is denoted by
\begin{equation}
\label{eq:prefix_loss}
\mathcal{L}_{\rm prefix}
=\ell_{\rm rec}(\vect{x},\hat{\vect{x}}_{K_{\rm tr}}),
\end{equation}
In Eq.~\eqref{eq:prefix_loss}, $\ell_{\rm rec}$ denotes the reconstruction loss used at the corresponding training stage. Because early positions survive more truncation patterns, Tail Token Drop establishes prefix usability and an implicit coarse-to-fine ordering. Reconstruction supervision alone, however, does not explicitly require the early tokens to represent high-level semantics.

\subsubsection{Position-Weighted DINOv2 Supervision}

We introduce a frozen DINOv2 teacher~\cite{oquab2024dinov2} to provide an explicit global-semantic target. Before quantization, the latent sequence is summarized by the position-weighted pooling operation in Eq.~\eqref{eq:pos_weighted}:
\begin{equation}
\label{eq:pos_weighted}
\vect{h}_{\rm sem}=\sum_{i=1}^{N}w_i\vect{h}_i,\qquad
w_i=\frac{a_i}{\sum_{j=1}^{N}a_j},
\end{equation}
where $a_1\ge a_2\ge\cdots\ge a_N>0$. We use the fixed exponential decay in Eq.~\eqref{eq:exp_weight} by default,
\begin{equation}
\label{eq:exp_weight}
a_i=\exp\!\left(-\lambda\,\frac{i-1}{N-1}\right),
\end{equation}
with decay rate $\lambda=3.0$, so that the last token's weight is $e^{-\lambda}\approx0.05$, about one-twentieth that of the first token. This value was chosen empirically to balance semantic preservation against reconstruction fidelity: a larger $\lambda$ over-concentrates the supervision on the earliest tokens, while a smaller $\lambda$ flattens the weighting toward a uniform average and weakens the ordering signal. The asymmetric weights assign greater responsibility for the global representation to early positions.

A learnable projector $P_\xi$ maps the pooled encoder latent to the DINOv2 feature space. Let $\vect{d}(\vect{x})$ be the frozen DINOv2 CLS representation of the same image. The semantic objective is defined in Eq.~\eqref{eq:align_loss} as
\begin{equation}
\label{eq:align_loss}
\mathcal{L}_{\rm sem}
=1-\frac{P_\xi(\vect{h}_{\rm sem})^\top\vect{d}(\vect{x})}
{\|P_\xi(\vect{h}_{\rm sem})\|_2\|\vect{d}(\vect{x})\|_2}.
\end{equation}
This objective does not force each token to imitate a DINOv2 feature. Instead, it makes the weighted early tokens collectively preserve the teacher's global semantics, while Tail Token Drop ensures that the same information remains useful after discrete quantization and prefix decoding.

\subsubsection{Two-Stage Optimization}

Training follows a two-stage schedule. Stage~1 jointly learns the semantic encoder, quantizer, and image decoder for semantic ordering and prefix reconstruction using Eq.~\eqref{eq:stage1_loss}:
\begin{equation}
\label{eq:stage1_loss}
\mathcal{L}_{\rm tok}^{(1)}
=\mathcal{L}_{\rm prefix}
+\lambda_{\rm q}\mathcal{L}_{\rm q}
+\lambda_{\rm sem}\mathcal{L}_{\rm sem},
\end{equation}
where $\mathcal{L}_{\rm q}$ is the quantizer loss. Following the decoder fine-tuning protocol of TiTok and One-D-Piece~\cite{titok2024, one_d_piece2025}, Stage~2 freezes the semantic encoder and quantizer, removes the DINOv2 loss, and fine-tunes only the image decoder for reconstruction quality using Eq.~\eqref{eq:stage2_loss}:
\begin{equation}
\label{eq:stage2_loss}
\mathcal{L}_{\rm tok}^{(2)}
=\lambda_{\rm L2}\mathcal{L}_{\rm L2}
+\lambda_{\rm perc}\mathcal{L}_{\rm perc}
+\lambda_{\rm adv}\mathcal{L}_{\rm GAN},
\end{equation}
where $\mathcal{L}_{\rm L2}$ is the pixel-level mean squared error, $\mathcal{L}_{\rm perc}$ is the VGG-based perceptual loss~\cite{johnson2016}, and $\mathcal{L}_{\rm GAN}$ is the adversarial loss from a PatchGAN discriminator~\cite{pix2pix2017}.

Overall, Stage~1 learns a semantically ordered and prefix-decodable representation through reconstruction, quantization, and DINOv2 losses. Stage~2 keeps the learned semantic encoder and quantizer fixed and fine-tunes the image decoder with pixel, perceptual, and adversarial reconstruction losses. Tail Token Drop remains active in both stages, so the decoder is optimized for reconstructions from variable-length prefixes.

\subsection{Learned Token Quantity Selector}
\label{sec:selector}

Once the encoder supports reliable reconstruction at different token counts, the remaining question is how many tokens a particular image requires. We learn the image-dependent rate--quality relationship with a selector, then combine its predicted content requirement with the available payload limit at inference.

\subsubsection{Offline Quality-Curve Construction}

Different images require different prefix lengths to reach the same reconstruction quality. Instead of learning a black-box mapping from an image--payload pair directly to one token count, we model this content dependence explicitly. We freeze the trained encoder and evaluate each image at the exponentially spaced prefix lengths in Eq.~\eqref{eq:candidate_budgets}:
\begin{equation}
\label{eq:candidate_budgets}
\mathcal{K}=\{2^j: j=0,\ldots,\lfloor\log_2N\rfloor\}\cup\{N\}
=\{\kappa_1<\cdots<\kappa_M\}.
\end{equation}
Here, $M=|\mathcal{K}|$; for $N=256$, $\mathcal{K}=\{1,2,4,8,16,32,64,128,256\}$.
For $\kappa\in\mathcal{K}$, direct prefix decoding is defined by Eq.~\eqref{eq:curve_recon}:
\begin{equation}
\label{eq:curve_recon}
\hat{\vect{x}}_\kappa=D_\psi(\vect{t}_{1:\kappa}),
\end{equation}
and its normalized quality label is defined by Eq.~\eqref{eq:quality_label}:
\begin{equation}
\label{eq:quality_label}
Q(\vect{x},\kappa)
=\exp\left[-\alpha\operatorname{MSE}(\vect{x},\hat{\vect{x}}_\kappa)\right],
\end{equation}
where images are scaled to $[0,1]$ and $\alpha=24$ in our default setting. To remove small non-monotonic fluctuations caused by reconstruction noise, the supervision target is the cumulative maximum in Eq.~\eqref{eq:monotonic_quality}:
\begin{equation}
\label{eq:monotonic_quality}
q_j(\vect{x})=\max_{1\le r\le j}Q(\vect{x},\kappa_r),\qquad
\vect{q}(\vect{x})=[q_1(\vect{x}),\ldots,q_M(\vect{x})].
\end{equation}

\subsubsection{Quality-Curve Regressor}

The selector input is a six-dimensional descriptor $\vect{f}(\vect{x})$ comprising (i)~normalized RGB variances, (ii)~mean horizontal and vertical Sobel-gradient magnitudes, and (iii)~the high-frequency DCT-energy ratio. A two-layer MLP with hidden width 64 and ReLU hidden activation followed by a Sigmoid output predicts one quality value for each candidate budget:
\begin{equation}
\label{eq:selector}
\hat{\vect{q}}(\vect{x})=\sigma\!\left(\mathcal{S}_\phi(\vect{f}(\vect{x}))\right)
=[\hat q_1(\vect{x}),\ldots,\hat q_M(\vect{x})]\in[0,1]^M.
\end{equation}
Here, $\sigma(\cdot)$ denotes the Sigmoid function.
The selector is optimized with the element-wise Smooth L1 loss in Eq.~\eqref{eq:selector_loss}:
\begin{equation}
\label{eq:selector_loss}
\mathcal{L}_{\rm sel}
=\frac{1}{M}\sum_{j=1}^{M}
\operatorname{SmoothL1}\left(\hat q_j(\vect{x}),q_j(\vect{x})\right).
\end{equation}
Predicting the full curve provides more supervision than regressing a single budget and allows the same trained selector to support different target qualities at deployment.

\subsubsection{Decoupled Content and Channel Decision}

For a requested quality $Q_{\rm tar}$, the predicted curve yields the smallest content-sufficient candidate in Eq.~\eqref{eq:k_req}:
\begin{equation}
\label{eq:k_req}
K_{\rm req}=\min\{\kappa_j\in\mathcal{K}:\hat q_j(\vect{x})\ge Q_{\rm tar}\}.
\end{equation}
If no candidate reaches the target, $K_{\rm req}$ is set to $N$. Independently, the communication interface supplies an available information-bit payload $B_{\rm ch}$, which imposes the channel-supported budget in Eq.~\eqref{eq:k_ch}:
\begin{equation}
\label{eq:k_ch}
K_{\rm ch}=\min\left(N,\left\lfloor\frac{B_{\rm ch}}{b_{\rm tok}}\right\rfloor\right).
\end{equation}
The transmitted budget is then determined by Eq.~\eqref{eq:budget_rule}:
\begin{equation}
\label{eq:budget_rule}
K=\min(K_{\rm req},K_{\rm ch}).
\end{equation}

The learned MLP models only the content-dependent rate--quality relationship. The payload limit is supplied externally at inference, so changing it does not require retraining the selector. When $K_{\rm req}>K_{\rm ch}$, STAC transmits $K_{\rm ch}$ tokens and reports a payload-limited decision rather than claiming that the target quality is feasible.

\subsection{Generative Detail Reconstruction}
\label{sec:gen_recon}

When the available payload permits only a few tokens, the received prefix retains global semantic information but does not provide enough source evidence for high-fidelity details. We therefore formulate extreme low-rate reconstruction as conditional completion of the untransmitted tokens. Purrception~\cite{purrception2026} performs variational flow matching over two-dimensional codebook-token grids; we extend its continuous codebook-embedding formulation to our one-dimensional, semantically ordered token sequence. The learning target remains categorical token prediction. Given a decoded prefix $\hat{\vect{t}}_{1:K}$ and its known-position mask $\vect{m}$, the conditional generator and image decoder produce the reconstruction in Eq.~\eqref{eq:refine}:
\begin{equation}
\label{eq:refine}
\tilde{\vect{t}}=G_\omega(\hat{\vect{t}},\vect{m}), \qquad
\hat{\vect{x}}=D_\psi(\tilde{\vect{t}}).
\end{equation}
The network $F_\omega$ produces the per-step logits used by $G_\omega$.

\subsubsection{Conditional Token Representation}

The receiver forms a mask $\vect{m}\in\{0,1\}^{N}$, where $m_i=1$ for $i\le K$ and $m_i=0$ otherwise. Let $\vect{e}_j\in\mathbb{R}^{d}$ denote codebook entry $j$. The conditioning embedding at position $i$ is given by Eq.~\eqref{eq:known_embedding}:
\begin{equation}
\label{eq:known_embedding}
\vect{e}^{\rm known}_i=
\begin{cases}
\vect{e}_{\hat t_i}, & m_i=1,\\
\vect{e}_{\rm mask}, & m_i=0,
\end{cases}
\end{equation}
where $\vect{e}_{\rm mask}$ is a learned placeholder embedding. The clean embedding sequence is defined in Eq.~\eqref{eq:clean_embedding}:
\begin{equation}
\label{eq:clean_embedding}
\vect{z}_1=[\vect{e}_{t_1},\ldots,\vect{e}_{t_N}]\in\mathbb{R}^{N\times d}.
\end{equation}
During training, the known prefix length is randomly sampled and $\hat t_i=t_i$ at known positions. We adopt a curriculum learning strategy: early in training, the known prefix length is sampled uniformly from $\{0,\ldots,32\}$ tokens, allowing the model to learn from easier conditions with substantial context. As training progresses, the upper bound is gradually reduced to 2 tokens, so that the model is ultimately trained to generate plausible completions from an extremely short semantic prefix.

\subsubsection{Categorical Endpoint Prediction and Variational Flow Matching}

\begin{figure}[!t]
\centering
\noindent\includegraphics[width=0.78\columnwidth]{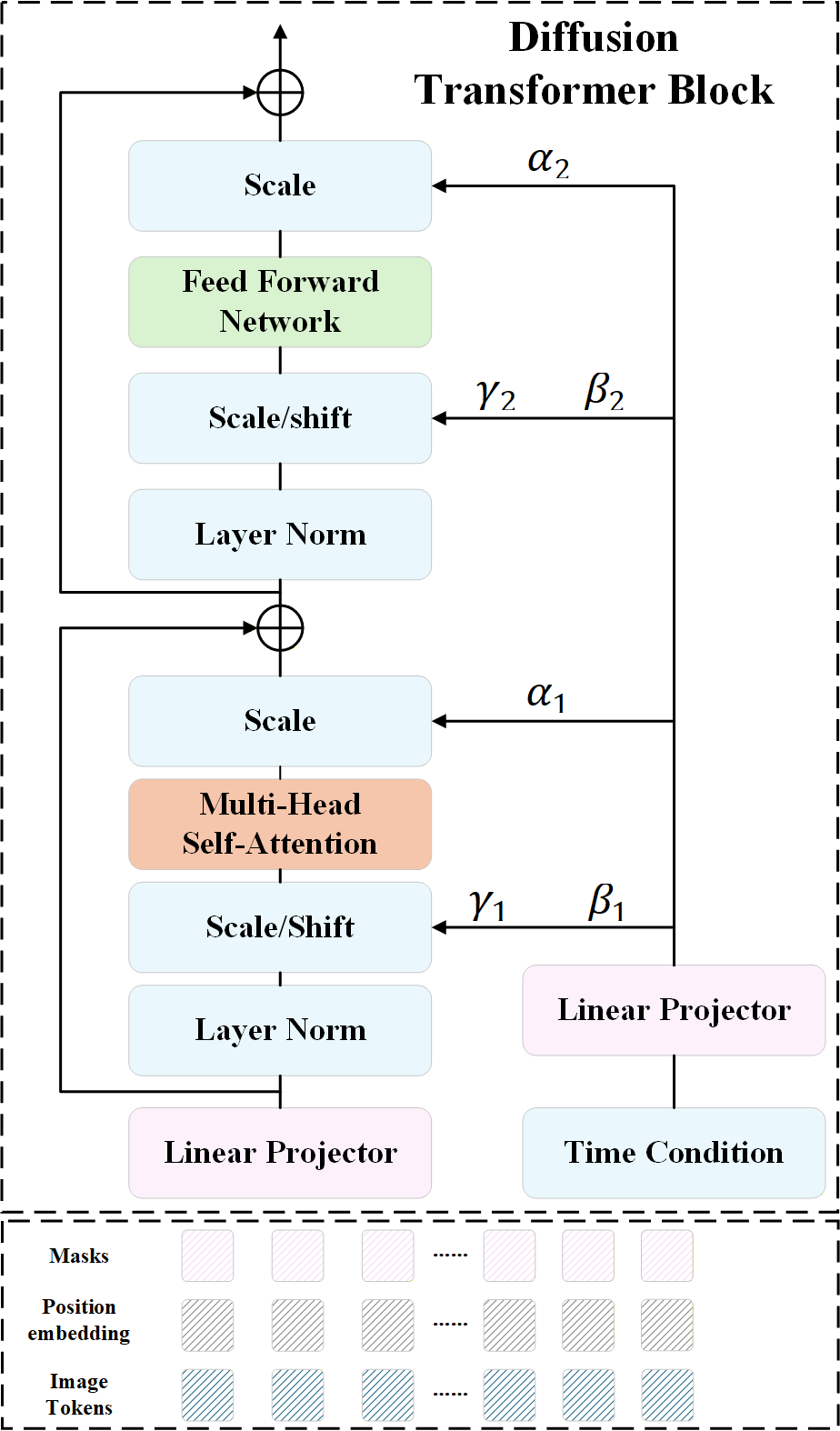}
\caption{Time-conditioned Transformer block used by the token completion model, following the Diffusion Transformer design~\cite{dit2023}. The noisy token embeddings are combined with position and known-mask information, while the time embedding modulates attention and feed-forward layers through adaptive scale and shift parameters.}
\label{fig:diffusion_model}
\end{figure}

We draw $\vect{z}_0\sim\mathcal{N}(\vect{0},\vect{I})$ and $s\sim\mathcal{U}[\epsilon,1)$. Known positions remain clamped, while unknown positions follow the linear path in Eq.~\eqref{eq:token_path}:
\begin{equation}
\label{eq:token_path}
\vect{z}_{s,i}=
\begin{cases}
\vect{e}_{t_i}, & m_i=1,\\
s\vect{e}_{t_i}+(1-s)\vect{z}_{0,i}, & m_i=0.
\end{cases}
\end{equation}
A time-conditioned Transformer following the Diffusion Transformer architecture~\cite{dit2023} (Fig.~\ref{fig:diffusion_model}) receives $\vect{z}_s$, $s$, the known token embeddings, and $\vect{m}$, and predicts the codebook logits in Eq.~\eqref{eq:token_logits} at every position:
\begin{equation}
\label{eq:token_logits}
\vect{\ell}_\omega
=F_\omega(\vect{z}_s,s,\vect{e}^{\rm known},\vect{m})
\in\mathbb{R}^{N\times|\mathcal{C}|}.
\end{equation}
During training, a fraction of samples is presented without prefix conditioning: all positions are treated as unknown and follow the noisy path in Eq.~\eqref{eq:token_path}. This yields the unconditional predictions used for classifier-free guidance. The main objective predicts the categorical clean endpoint through the cross-entropy in Eq.~\eqref{eq:flow_ce} over unknown positions only:
\begin{equation}
\label{eq:flow_ce}
\mathcal{L}_{\rm CE}
=-\frac{1}{\sum_i(1-m_i)}
\sum_{i=1}^{N}(1-m_i)
\log\operatorname{softmax}(\vect{\ell}_{\omega,i})_{t_i}.
\end{equation}
A small logit-normalization regularizer is added in the objective in Eq.~\eqref{eq:flow_loss},
\begin{equation}
\label{eq:flow_loss}
\mathcal{L}_{\rm gen}
=\mathcal{L}_{\rm CE}
+\lambda_z\mathcal{L}_{z},\qquad \lambda_z=10^{-5}.
\end{equation}
Here, the regularizer is
\begin{equation}
\label{eq:z_loss}
\mathcal{L}_{z}=\frac{1}{\sum_i(1-m_i)}\sum_{i=1}^{N}(1-m_i)
\left[\log\sum_{j=1}^{|\mathcal{C}|}\exp(\ell_{\omega,i,j})\right]^2
\end{equation}
Equation~\eqref{eq:z_loss} penalizes large softmax log-partition values to keep the logits well-scaled. Ignoring known positions focuses learning capacity on tail completion and prevents the loss from being dominated by tokens already supplied as conditions.

\subsubsection{Velocity Construction and Sampling}

At sampling time, the clean endpoint $\vect{z}_1$ is unknown. At each integration step, the model converts its logits into the categorical distribution in Eq.~\eqref{eq:codebook_prob} over the codebook:
\begin{equation}
\label{eq:codebook_prob}
p_{i,j}
=\operatorname{softmax}(\vect{\ell}_{\omega,i}/\tau)_j,
\end{equation}
and computes the probability-weighted codebook embedding in Eq.~\eqref{eq:codebook_mean}:
\begin{equation}
\label{eq:codebook_mean}
\vect{\mu}_i=\sum_{j=1}^{|\mathcal{C}|}p_{i,j}\vect{e}_j.
\end{equation}
Using $\vect{\mu}$ as an estimate of the clean endpoint in Eq.~\eqref{eq:token_path}, the velocity at an unknown position is defined in Eq.~\eqref{eq:velocity_estimate}:
\begin{equation}
\label{eq:velocity_estimate}
\vect{v}_{\omega,i}(\vect{z}_s,s,\vect{e}^{\rm known},\vect{m})
=\frac{\vect{\mu}_i-\vect{z}_{s,i}}{1-s},\qquad m_i=0.
\end{equation}
Starting from Gaussian noise, Euler integration updates unknown positions according to Eq.~\eqref{eq:euler_update}:
\begin{equation}
\label{eq:euler_update}
\vect{z}_{s+\Delta s,i}
=\vect{z}_{s,i}+\Delta s\,
\vect{v}_{\omega,i}(\vect{z}_s,s,\vect{e}^{\rm known},\vect{m}),\qquad m_i=0,
\end{equation}
while known prefix positions are clamped to their received codebook embeddings. We use 100 steps, temperature $\tau=0.9$, and classifier-free guidance scale $w_{\rm cfg}=2.0$ by default. With conditional and unconditional logits $\vect{\ell}_{\rm c}$ and $\vect{\ell}_{\rm u}$, the classifier-free guided logits are given by Eq.~\eqref{eq:cfg}:
\begin{equation}
\label{eq:cfg}
\vect{\ell}_{\rm guide}
=\vect{\ell}_{\rm u}
+w_{\rm cfg}(\vect{\ell}_{\rm c}-\vect{\ell}_{\rm u}).
\end{equation}

During sampling, these guided logits $\vect{\ell}_{\rm guide}$ replace $\vect{\ell}_\omega$ in Eq.~\eqref{eq:codebook_prob}. After integration, each unknown embedding is quantized to its nearest codebook entry, the received prefix ids are restored exactly, and the frozen image decoder produces the final image.

\section{Experiments}
\label{sec:experiments}

\subsection{Experimental Setup}

\subsubsection{Dataset and Metrics}
We evaluate on the 50,000-image validation set of ImageNet-1K~\cite{imagenet2009, russakovsky2015ilsvrc}, with all images resized to $256 \times 256$. We report validation-set averages of PSNR and SSIM~\cite{ssim2004} for full-reference fidelity, and LPIPS~\cite{lpips2018} for perceptual similarity. For generative completion, we also report FID~\cite{fid2017} and per-image inference time.

\subsubsection{Implementation Details}
The key experimental hyperparameters are summarized in Table~\ref{tab:hyperparameters}. All experiments were conducted on 2$\times$ NVIDIA RTX PRO 6000 Blackwell GPUs.

\begin{table}[!t]
\caption{Key Experimental Hyperparameters}
\label{tab:hyperparameters}
\centering
\small
\setlength{\tabcolsep}{4pt}
\renewcommand{\arraystretch}{1.1}
\begin{tabular}{l|l|l}
\toprule
\textbf{Module} & \textbf{Hyperparameter} & \textbf{Value} \\
\midrule
\multirow{6}{*}{Encoder}
& Image resolution & $256\times256$ \\
& Sequence / codebook size & 256 / 4096 \\
& Attention heads & 16 \\
& DINOv2 teacher & DINOv2-Base \\
& \makecell[l]{Stage 1 / decoder\\fine-tuning epochs} & 600 / 600 \\
& \makecell[l]{Stage 1 / decoder\\fine-tuning learning rate} & $10^{-4}$ / $5\times10^{-5}$ \\
\midrule
\multirow{4}{*}{Selector}
& Hidden dimension & 64 \\
& Candidate budgets & 9 \\
& Training epochs / learning rate & 100 / $10^{-3}$ \\
& Target quality $Q_{\rm tar}$ & 0.85 \\
\midrule
\multirow{5}{*}{Generator}
& Hidden dimension / depth & 384 / 8 \\
& Attention heads & 6 \\
& Training epochs / learning rate & 500 / $10^{-4}$ \\
& Sampling steps / temperature & 100 / 0.9 \\
& CFG scale & 2.0 \\
\bottomrule
\end{tabular}
\end{table}

\subsection{Experiment 1: Effect of DINOv2 Semantic Ordering}

To evaluate the effectiveness of DINOv2-aligned semantic ordering, we compare STAC with the original One-D-Piece~\cite{one_d_piece2025} across varying prefix lengths. Both methods use the same encoder-decoder architecture and are trained under identical settings; the only difference is whether the encoder receives DINOv2 semantic supervision.

\begin{figure*}[!t]
\centering
\noindent\includegraphics[width=\textwidth]{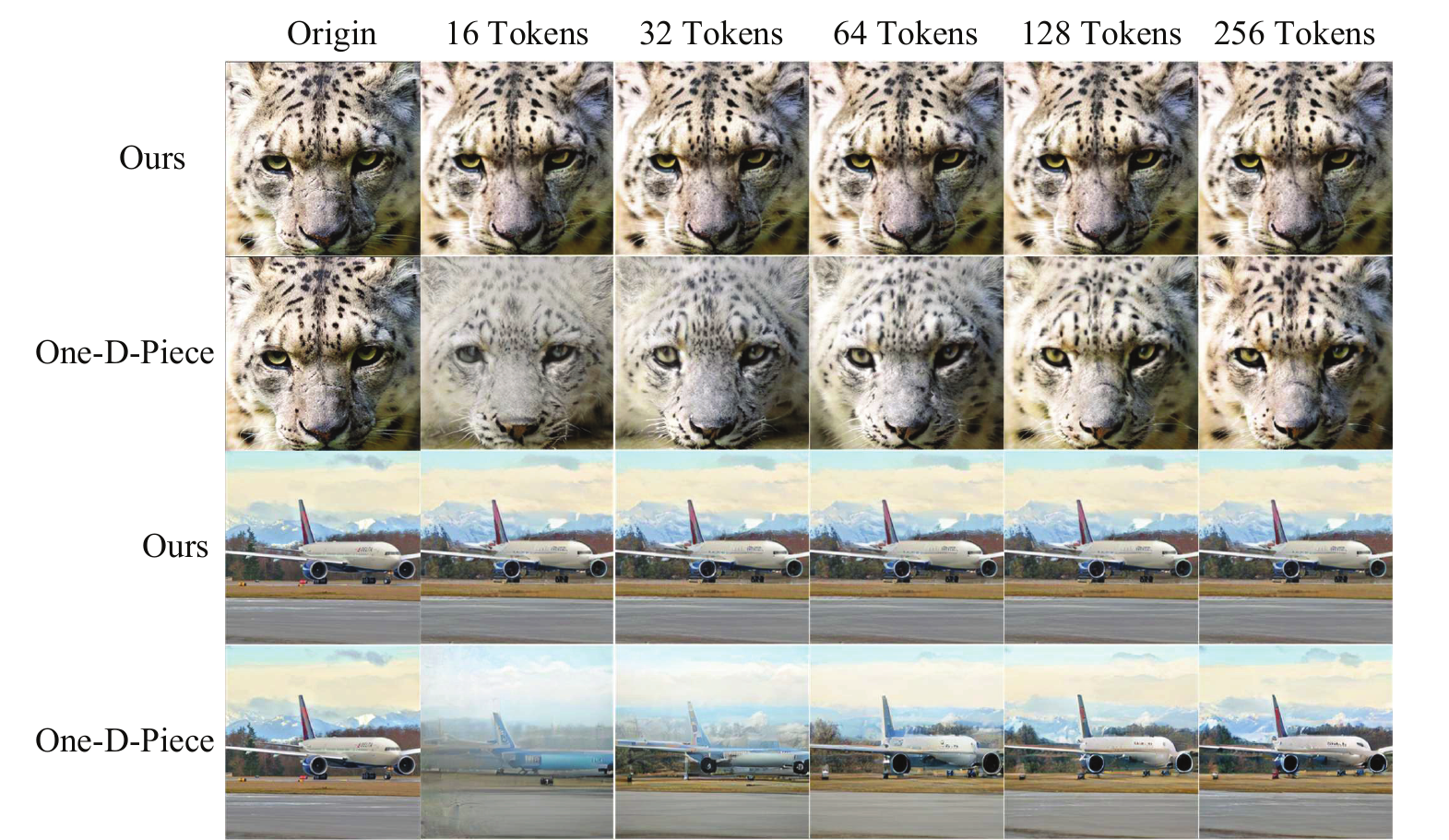}
\caption{Progressive prefix reconstruction under moderate token budgets ($K=16,32,64,128,256$). Compared with One-D-Piece, STAC preserves the main object structure more consistently and reaches a stable reconstruction with a substantially shorter prefix.}
\label{fig:dino_compare_1}
\end{figure*}

\begin{figure*}[!t]
\centering
\noindent\includegraphics[width=\textwidth]{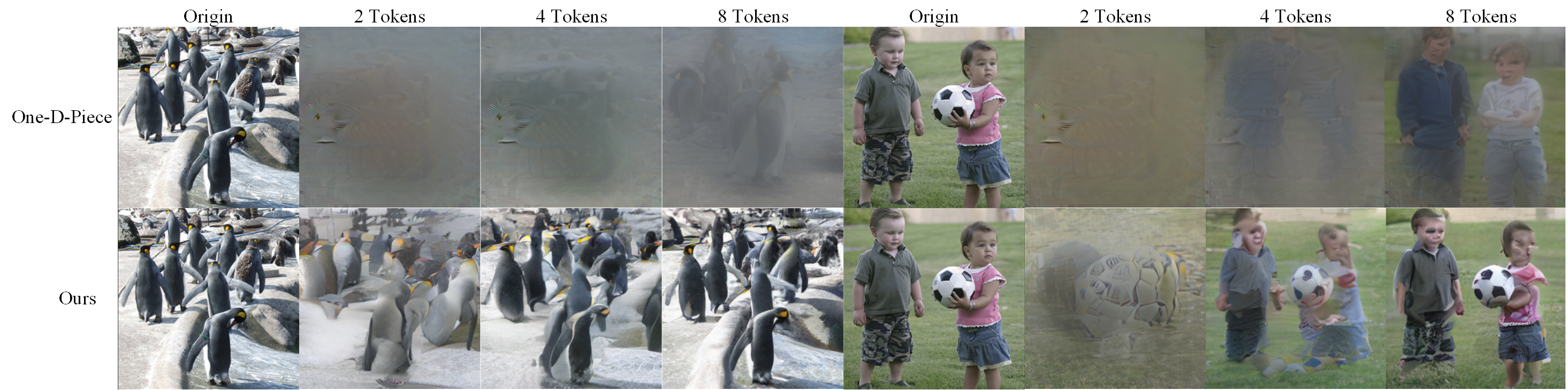}
\caption{Extreme-prefix reconstruction with $K=2,4,8$ tokens. The DINOv2-aligned encoder places more recognizable semantic cues in the first few tokens, whereas the baseline prefixes often produce low-contrast or semantically mismatched reconstructions.}
\label{fig:dino_compare_2}
\end{figure*}

\begin{figure*}[!t]
\centering
\noindent\includegraphics[width=0.80\textwidth]{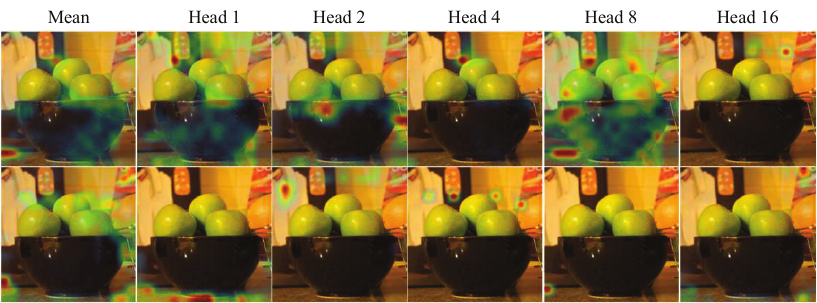}
\caption{Attention maps of the first query token over image patches: STAC (top row) versus One-D-Piece (bottom row). Columns show the mean attention and heads 1, 2, 4, 8, and 16. STAC consistently attends to the fruit-and-bowl region and its surrounding context, whereas One-D-Piece exhibits weaker, spatially fragmented responses that often emphasize isolated local patches.}
\label{fig:attention}
\end{figure*}

\begin{table*}[!t]
  \caption{Effect of DINOv2 Semantic Ordering at Different Prefix Lengths (PSNR / SSIM)}
  \label{tab:dino_compare}
  \centering
  \begin{tabular}{l|cccccccc}
  \toprule
  \multirow{2}{*}{Method} & \multicolumn{8}{c}{Token Count $K$} \\
  \cmidrule{2-9}
   & 2 & 4 & 8 & 16 & 32 & 64 & 128 & 256 \\
  \midrule
  One-D-Piece
  & 13.17 / 0.409
  & 14.09 / 0.440
  & 16.91 / 0.510
  & 18.05 / 0.539
  & 21.74 / 0.582
  & 22.90 / 0.599
  & 23.06 / 0.607
  & 23.08 / 0.623 \\
  \textbf{STAC (Ours)}
  & 14.99 / 0.427
  & 18.48 / 0.501
  & 23.54 / 0.661
  & 24.92 / 0.694
  & 25.11 / 0.698
  & 25.18 / 0.700
  & 25.23 / 0.702
  & 25.27 / 0.703 \\
  \bottomrule
  \end{tabular}
  \end{table*}

Table~\ref{tab:dino_compare} shows that STAC outperforms One-D-Piece at every prefix length. The PSNR/SSIM gains are 4.39~dB/0.061 at $K=4$ and 6.63~dB/0.151 at $K=8$. The largest PSNR gain is 6.87~dB at $K=16$. From $K=32$ to $K=256$, STAC increases by only 0.16~dB and 0.005 SSIM. DINOv2 alignment pushes global image semantics toward early positions, and Tail Token Drop makes these positions useful for decoding. In contrast, One-D-Piece has no semantic objective that explicitly prioritizes its early tokens. Thus, in this setting, the early STAC tokens carry most of the reconstruction utility.

The visual results in Figs.~\ref{fig:dino_compare_1} and \ref{fig:dino_compare_2} follow the same trend. At $K=2$--$8$, STAC recovers clearer object categories and layouts. At larger budgets, it preserves object structure with fewer tokens. Fig.~\ref{fig:attention} provides additional evidence for this behavior. The top row shows STAC: its mean attention and several individual heads cover the fruit-and-bowl region together with the surrounding context, suggesting that the first query token draws on global scene information rather than only a local texture. The bottom row shows One-D-Piece: its responses are weaker and more spatially fragmented, with several heads emphasizing isolated patches instead of the complete semantic region. This comparison is consistent with DINOv2 alignment directing early STAC tokens toward globally meaningful visual content.

\subsection{Experiment 2: Token Quantity Selector Behavior}

We next examine the token selector. For each image, the smallest candidate budget whose predicted quality reaches $Q_{\rm tar}=0.85$ defines $K_{\rm req}$ (Eq.~\eqref{eq:k_req}). We then vary the available payload through SNR and bandwidth settings, which determines $K_{\rm ch}$ and the transmitted budget $K=\min(K_{\rm req},K_{\rm ch})$.

\begin{figure}[!t]
\centering
\noindent\includegraphics[width=0.92\columnwidth]{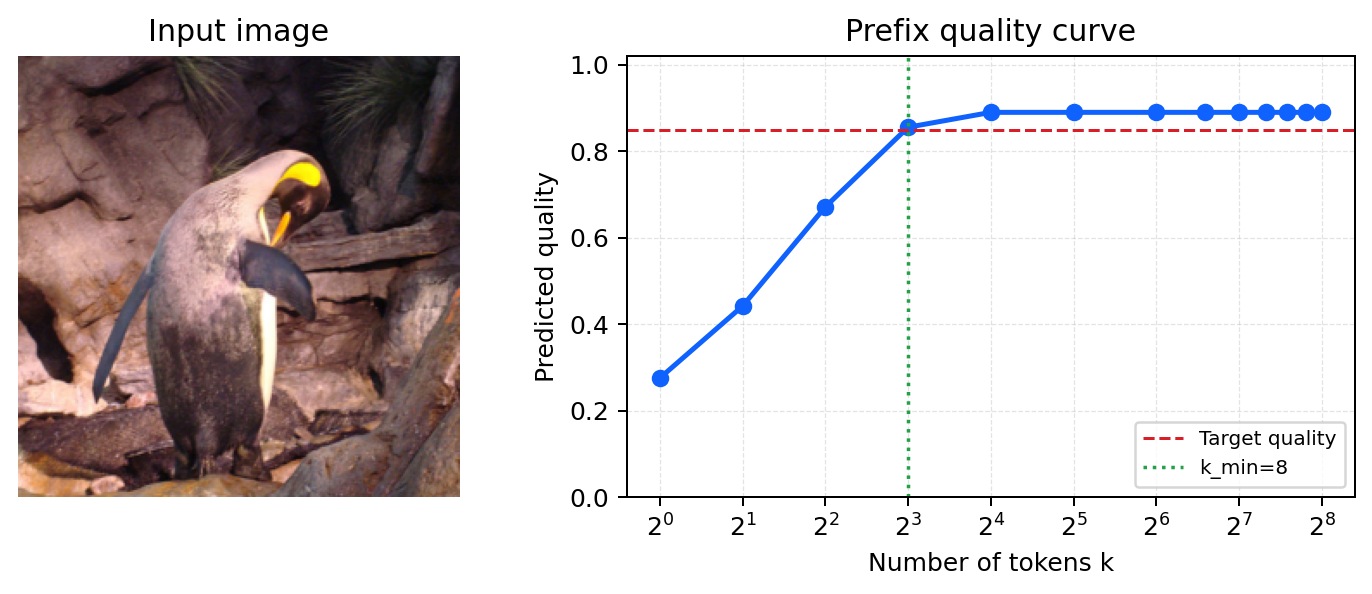}
\caption{Predicted prefix-quality curve for the first sample. The prediction first exceeds $Q_{\rm tar}=0.85$ at $K_{\rm req}=8$ and then saturates near 0.89.}
\label{fig:selector_0}
\end{figure}

\begin{figure}[!t]
\centering
\noindent\includegraphics[width=0.92\columnwidth]{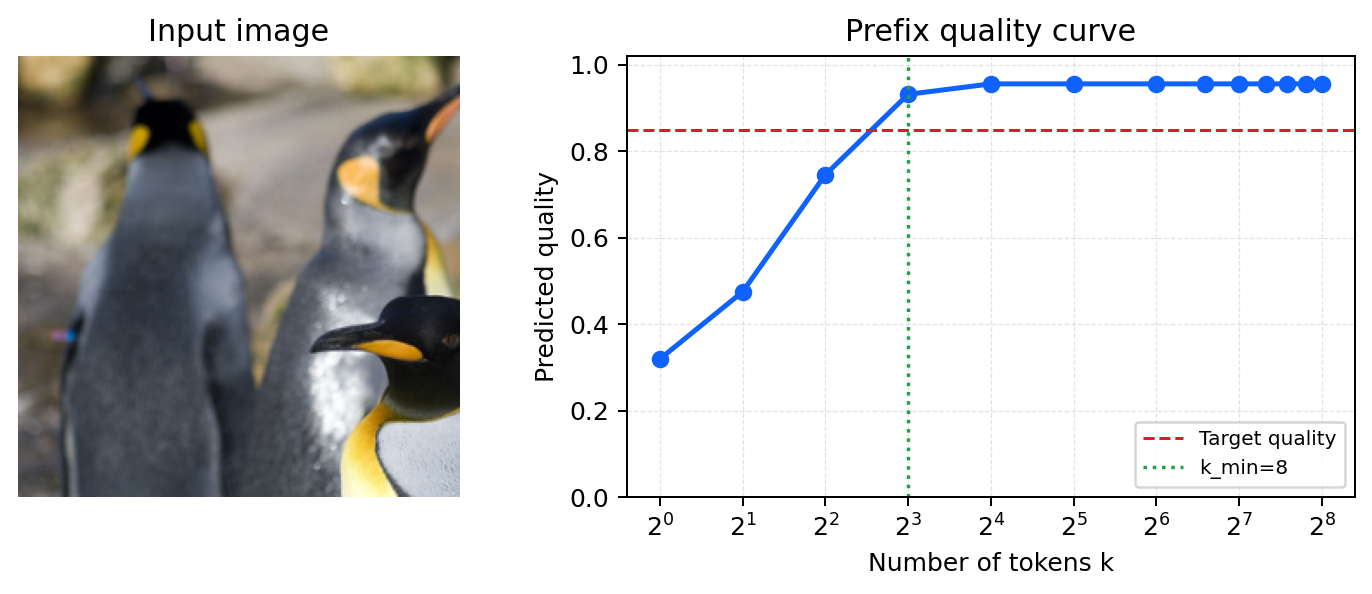}
\caption{Predicted prefix-quality curve for the second sample. The prediction first exceeds $Q_{\rm tar}=0.85$ at $K_{\rm req}=8$ and reaches a higher plateau than the first sample.}
\label{fig:selector_1}
\end{figure}

\begin{figure}[!t]
\centering
\noindent\includegraphics[width=\columnwidth]{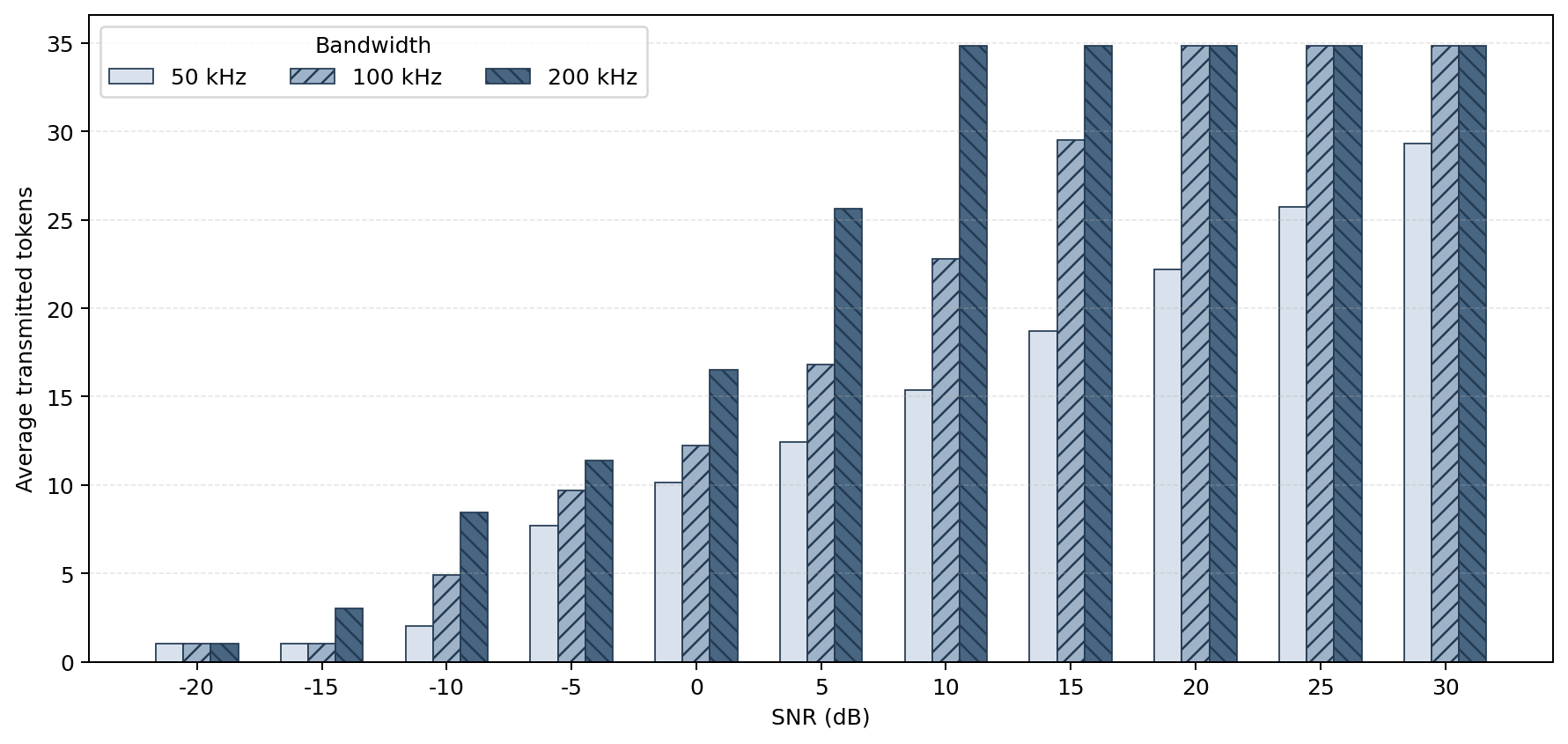}
\caption{Average transmitted token count under different SNR and bandwidth settings. Increasing either resource raises the channel-supported budget, while the average allocation saturates at approximately 35 tokens when the content requirement becomes the active limit.}
\label{fig:selector_dist}
\end{figure}

Figs.~\ref{fig:selector_0} and \ref{fig:selector_1} show two image-specific predicted quality curves. For both examples, the predicted score rises rapidly over the first eight tokens and then changes only marginally, illustrating how the selector represents diminishing returns for these images. These examples visualize the selector output; the operating range of the generative branch is assessed separately in Experiment~5 by comparing direct and generative decoding.

Fig.~\ref{fig:selector_dist} shows the payload effect. Higher SNR or bandwidth increases the transmitted budget until the content requirement becomes active. The 200-kHz setting reaches the average plateau near 35 tokens at 10~dB, whereas the 50-kHz setting remains payload-limited at 30~dB. The plateau means that additional payload does not improve the selected budget for these images. A fixed-rate scheme cannot make this distinction: it either sends too many tokens for simple images or too few for complex ones.

\subsection{Experiment 3: Comparison with Representative Baselines}

We compare STAC with VQGAN, SwinJSCC, and One-D-Piece. VQGAN is a discrete image-token baseline, and One-D-Piece is a variable-length encoder without the proposed DINOv2 supervision. SwinJSCC is a continuous JSCC reference. Its result is not rate-matched to STAC and is reported only as a high-rate reference.

\begin{table}[!t]
\caption{Full-Length Reconstruction Quality Compared with Representative Baselines}
\label{tab:discrete_compare}
\centering
\begin{tabular}{l|cc}
\toprule
Method & PSNR$\uparrow$ & SSIM$\uparrow$ \\
\midrule
VQGAN~\cite{vqgan2021} & 21.57 & 0.592 \\
SwinJSCC~\cite{swinjscc2025} & 31.60 & 0.850 \\
One-D-Piece~\cite{one_d_piece2025} & 23.08 & 0.623\\
\midrule
\textbf{STAC (Ours)} & 25.27 & 0.703\\
\bottomrule
\end{tabular}
\end{table}

\begin{figure*}[!t]
\centering
\noindent\includegraphics[width=0.8\textwidth]{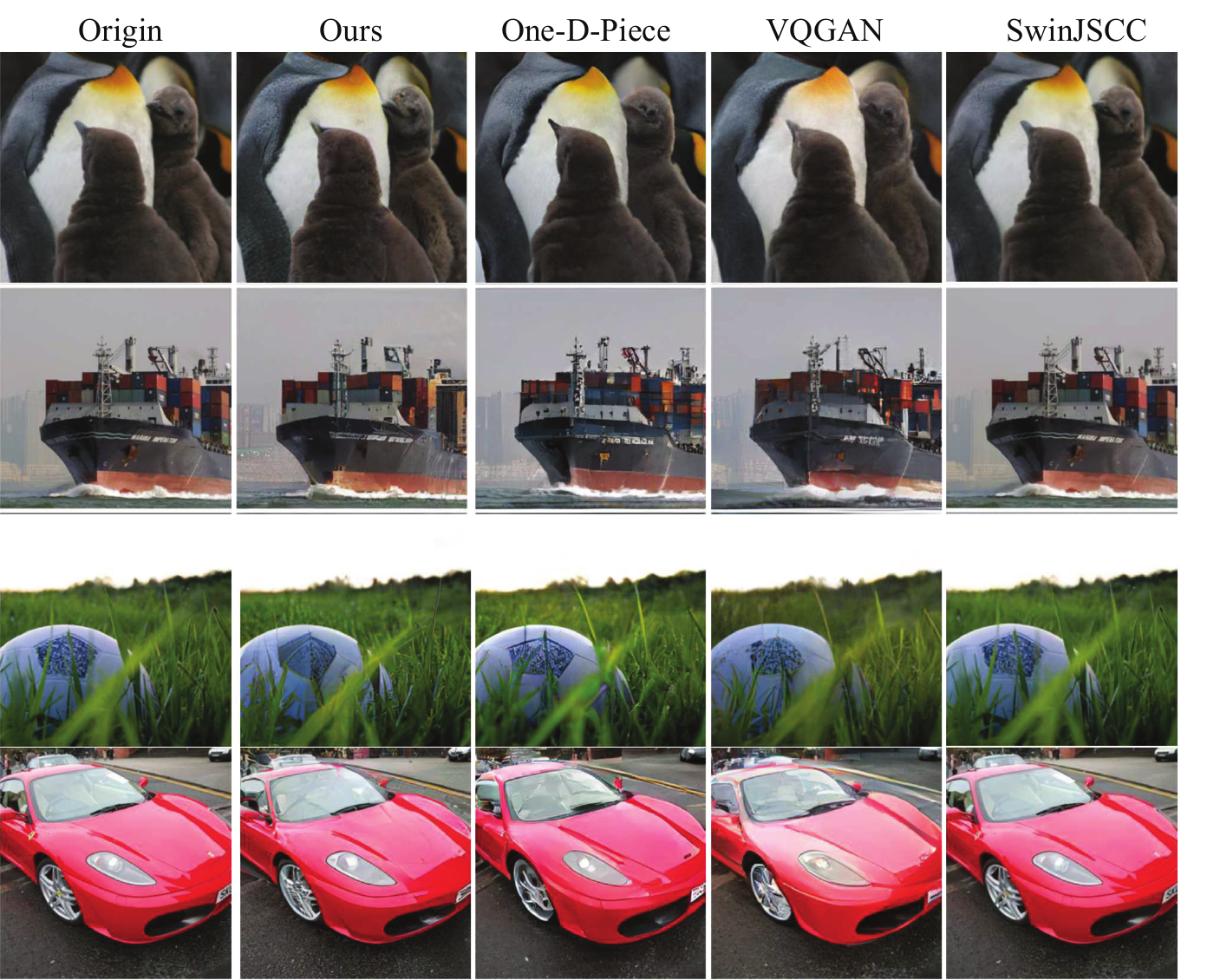}
\caption{Qualitative comparison with VQGAN, SwinJSCC, and One-D-Piece. The columns show the original image and reconstructions from each method under their corresponding transmission or tokenization settings.}
\label{fig:visual_256}
\end{figure*}

At $K=256$, STAC improves PSNR/SSIM by 3.70~dB/0.111 over VQGAN and by 2.19~dB/0.080 over One-D-Piece. These values are consistent with the $K=256$ column of Table~\ref{tab:dino_compare}. VQGAN is trained for full-image reconstruction and does not impose prefix decodability. One-D-Piece supports variable-length decoding, but does not align early tokens with global semantics. By combining both properties, STAC yields clearer object boundaries and color structure in Fig.~\ref{fig:visual_256}.

SwinJSCC obtains higher full-reference scores, but the comparison is not rate-matched. Continuous JSCC is naturally measured in channel uses, whereas STAC is measured in discrete source-token bits; converting floating-point latent values into storage bits would not provide an equivalent communication rate. A rate-matched comparison would require the same channel-use budget, SNR, and bandwidth. The SwinJSCC result is therefore reported only as a high-rate continuous reference.

\subsection{Experiment 4: Generative Model Comparison}

We compare MaskGIT~\cite{maskgit2022}, autoregressive generation, and the proposed conditional flow-matching model at $K=2$. MaskGIT predicts masked tokens iteratively, whereas the autoregressive model generates the tail sequentially. At this budget, 254 of 256 positions are missing, making the completion task most demanding.

 \begin{table}[!t]
  \caption{Generative Model Comparison at $K=2$}
  \label{tab:gen_compare}
  \centering
  \resizebox{\columnwidth}{!}{%
  \begin{tabular}{l|cccc}
  \toprule
  Model & PSNR$\uparrow$ & LPIPS$\downarrow$ & FID$\downarrow$
  & Time (ms)$\downarrow$ \\
  \midrule
  MaskGIT~\cite{maskgit2022}
  & 12.93 & 0.576 & 144.48 & \textbf{43.7} \\
  Autoregressive
  & 12.22 & 0.603 & 178.86 & 490.6 \\
  \textbf{Ours}
  & \textbf{22.28} & \textbf{0.202} & \textbf{48.04} & 664.2 \\
  \bottomrule
  \end{tabular}%
  }
  \end{table}

\begin{figure}[!t]
\centering
\noindent\includegraphics[width=0.94\columnwidth]{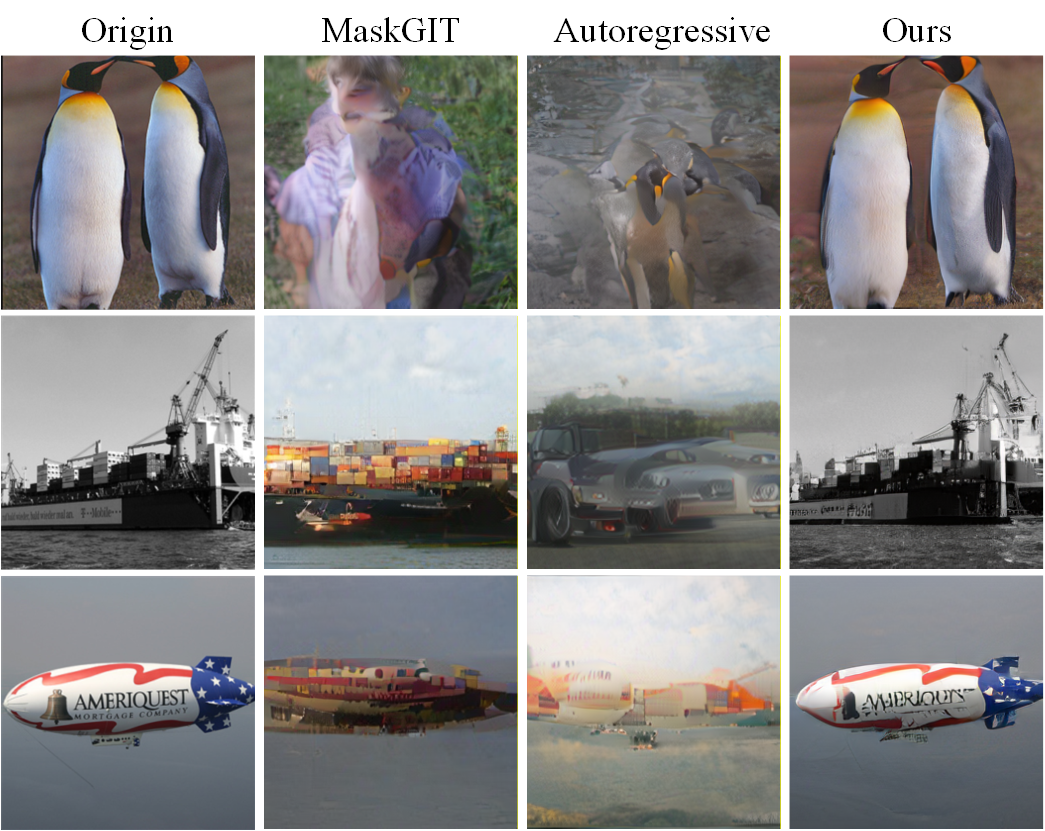}
\caption{Visual comparison of token completion methods at $K=2$. Our method preserves the source semantics and global composition more consistently, while MaskGIT and autoregressive generation frequently drift toward a different object or scene.}
\label{fig:gen_compare}
\end{figure}

Table~\ref{tab:gen_compare} shows that flow matching achieves the best reconstruction metrics. Its PSNR exceeds MaskGIT and autoregressive generation by 9.35 and 10.06~dB, respectively. It also gives the lowest LPIPS and FID. With only two observed tokens, MaskGIT and autoregressive generation can produce a plausible image but may drift from the source because the missing tail is weakly constrained. Our model keeps the received prefix fixed and uses it at every flow step to estimate the missing codebook embeddings. This produces stronger consistency in object category and global layout, as shown in Fig.~\ref{fig:gen_compare}.

Flow matching takes 664.2~ms per image, which is 15.2$\times$ the MaskGIT latency and 35.4\% more than autoregressive decoding. This cost is dominated by the 100-step sampler.

\subsection{Experiment 5: Extreme Compression with Generative Reconstruction}

We evaluate generative reconstruction under extremely short prefixes. Each token index uses 12 bits, so a $K$-token prefix has a source-token payload of $12K$ bits. Table~\ref{tab:rate_analysis} lists the resulting source compression ratios and effective rates; these values exclude channel coding and protocol overhead and therefore do not represent the over-the-air rate. Table~\ref{tab:extreme} compares direct decoding with token completion before decoding. The $K=16$ result is included as a diagnostic point beyond the intended extreme-rate operating range.

\begin{table}[!t]
\caption{Source-Payload Compression Ratio and Effective Rate at Representative Prefix Lengths}
\label{tab:rate_analysis}
\centering
\small
\begin{tabular}{c|c|c}
\toprule
$K$ & Compression Ratio & Effective Rate (bpp) \\
\midrule
2 & $65{,}536{:}1$ & $3.7\times10^{-4}$ \\
4 & $32{,}768{:}1$ & $7.3\times10^{-4}$ \\
8 & $16{,}384{:}1$ & $1.5\times10^{-3}$ \\
16 & $8{,}192{:}1$ & $2.9\times10^{-3}$ \\
32 & $4{,}096{:}1$ & $5.9\times10^{-3}$ \\
64 & $2{,}048{:}1$ & $1.2\times10^{-2}$ \\
128 & $1{,}024{:}1$ & $2.3\times10^{-2}$ \\
256 & $512{:}1$ & $4.7\times10^{-2}$ \\
\bottomrule
\end{tabular}
\end{table}

\begin{table}[!t]
  \caption{Direct Decoding vs. Generative Reconstruction at Extreme Token Counts}
  \label{tab:extreme}
  \centering
  \begin{tabular}{l|ccccc}
  \toprule
  \multirow{2}{*}{Method} & \multicolumn{5}{c}{Token Count $K$} \\
  \cmidrule{2-6}
   & 2 & 4 & 6 & 8 & 16 \\
  \midrule
  \multicolumn{6}{c}{PSNR (dB) $\uparrow$} \\
  \midrule
  Direct Decoding
  & 14.99 & 18.48 & 21.64 & 23.54& \textbf{24.92} \\
  \textbf{+ Generative (Ours)}
  & \textbf{22.28} & \textbf{23.06} & \textbf{23.16} & \textbf{23.89}& 23.13 \\
  \midrule
  \multicolumn{6}{c}{SSIM $\uparrow$} \\
  \midrule
  Direct Decoding
  & 0.427 & 0.501 & 0.600 &  0.661& \textbf{0.694} \\
  \textbf{+ Generative (Ours)}
  & \textbf{0.623} & \textbf{0.648} & \textbf{0.652} & \textbf{0.673}& 0.652 \\
  \midrule
  \multicolumn{6}{c}{LPIPS $\downarrow$} \\
  \midrule
  Direct Decoding
  & 0.543 & 0.357 & 0.225 & 0.181 & \textbf{0.158} \\
  \textbf{+ Generative (Ours)}
  & \textbf{0.202} & \textbf{0.181} & \textbf{0.180} & \textbf{0.176} & 0.179 \\
  \bottomrule
  \end{tabular}
\end{table}

\begin{figure*}[!t]
\centering
\noindent\includegraphics[width=\textwidth]{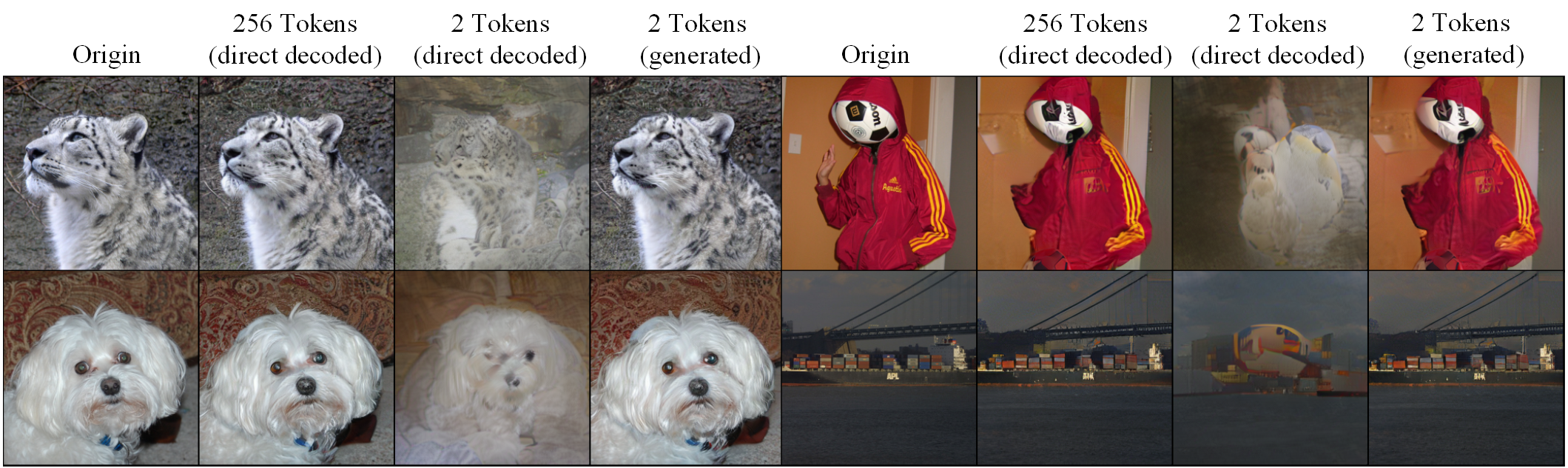}
\caption{Generative token completion with a 2-token prefix. Direct decoding from two tokens gives only a coarse semantic impression, while the generated completion produces a sharper and more plausible reconstruction conditioned on the received prefix.}
\label{fig:extreme_1}
\end{figure*}

\begin{figure*}[!t]
\centering
\noindent\includegraphics[width=\textwidth]{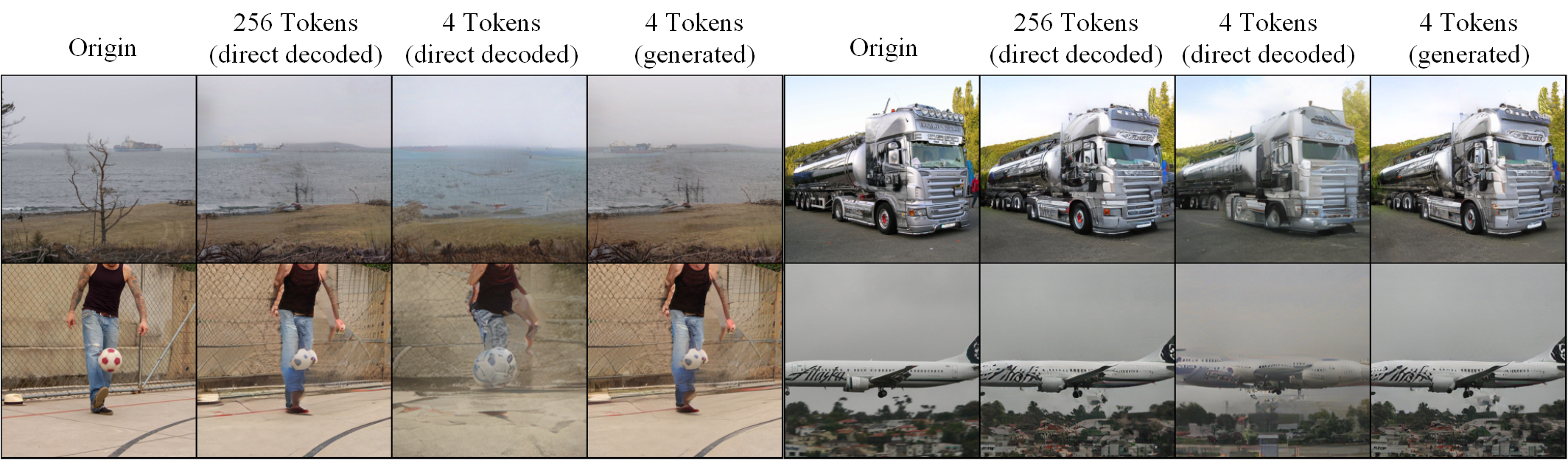}
\caption{Generative token completion with a 4-token prefix. Compared with direct short-prefix decoding, token completion restores more coherent object structure and local appearance, but the details are generated from learned priors rather than transmitted exactly.}
\label{fig:extreme_2}
\end{figure*}

Table~\ref{tab:extreme} shows that completion is most useful at $K=2$ and $K=4$. At $K=2$, it improves PSNR by 7.29~dB and SSIM by 0.196, and reduces LPIPS from 0.543 to 0.202. Direct decoding has too little source evidence in this regime, whereas the conditional prior can infer likely structure and appearance from the semantic prefix. The PSNR gain decreases to 1.52~dB at $K=6$ and 0.35~dB at $K=8$. At the diagnostic point $K=16$, direct decoding is better on all three metrics because it retains more actual image detail; generating a tail can then introduce unnecessary variation. Based on this crossover, we restrict generative decoding to $K\leq8$ and use direct decoding for larger token budgets.

Figures~\ref{fig:extreme_1} and \ref{fig:extreme_2} show the same trend. Completion improves structure and appearance at 2 or 4 tokens. The added details come from the learned prior and are not directly supported by transmitted source evidence, which motivates restricting generative completion to short prefixes.

\subsection{Experiment 6: Robustness under Digital Channels}

We test whether the token bitstream is compatible with a standard digital link. The selected prefix is serialized, channel-coded, modulated, and decoded over AWGN and Rayleigh fading channels. We evaluate BPSK, QPSK, and 16QAM with 5G NR LDPC and Polar codes at $K=2,4,8$. We report recovered-bit BER and end-to-end reconstruction quality.

\begin{figure*}[!t]
\centering
\noindent\includegraphics[width=0.78\textwidth]{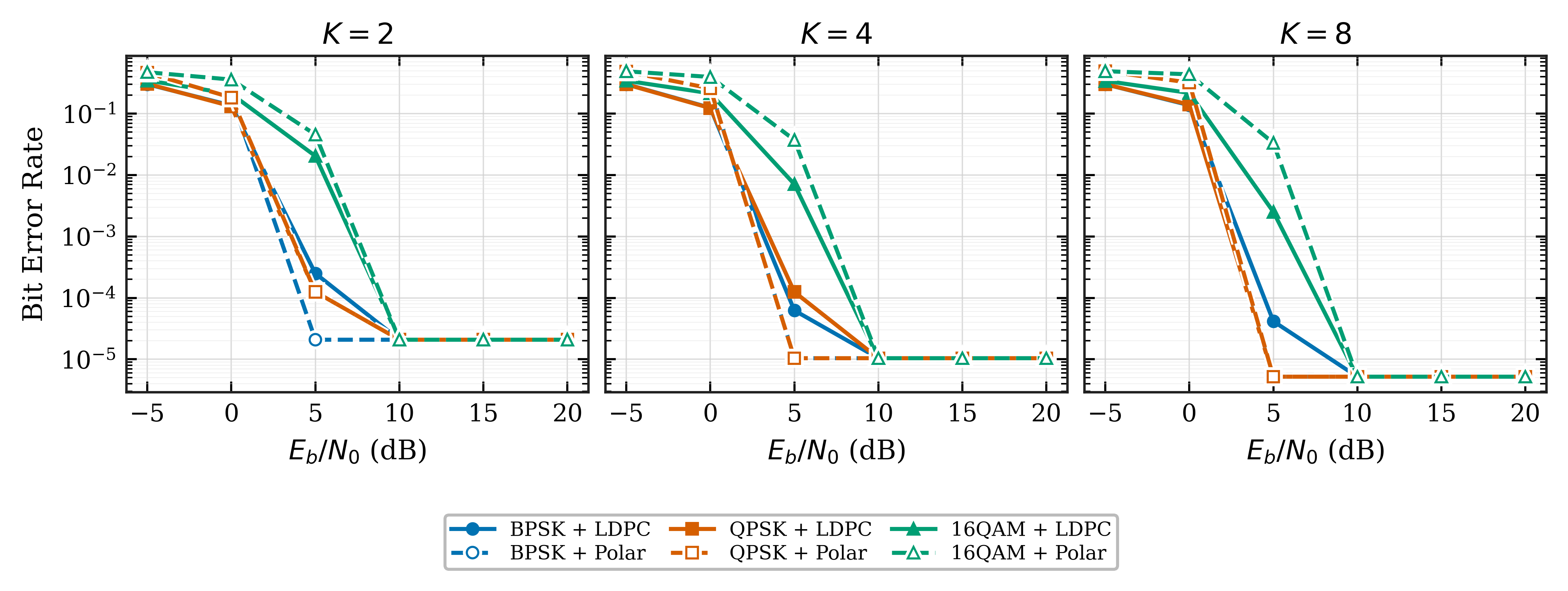}
\caption{Bit error rate versus $E_b/N_0$ over the AWGN channel for $K=2,4,8$. Each panel compares BPSK, QPSK, and 16QAM with LDPC and Polar coding. Lower-order modulation reaches the lowest measured BER at a smaller $E_b/N_0$ than 16QAM.}
\label{fig:ber_awgn}
\end{figure*}

\begin{figure*}[!t]
\centering
\noindent\includegraphics[width=0.78\textwidth]{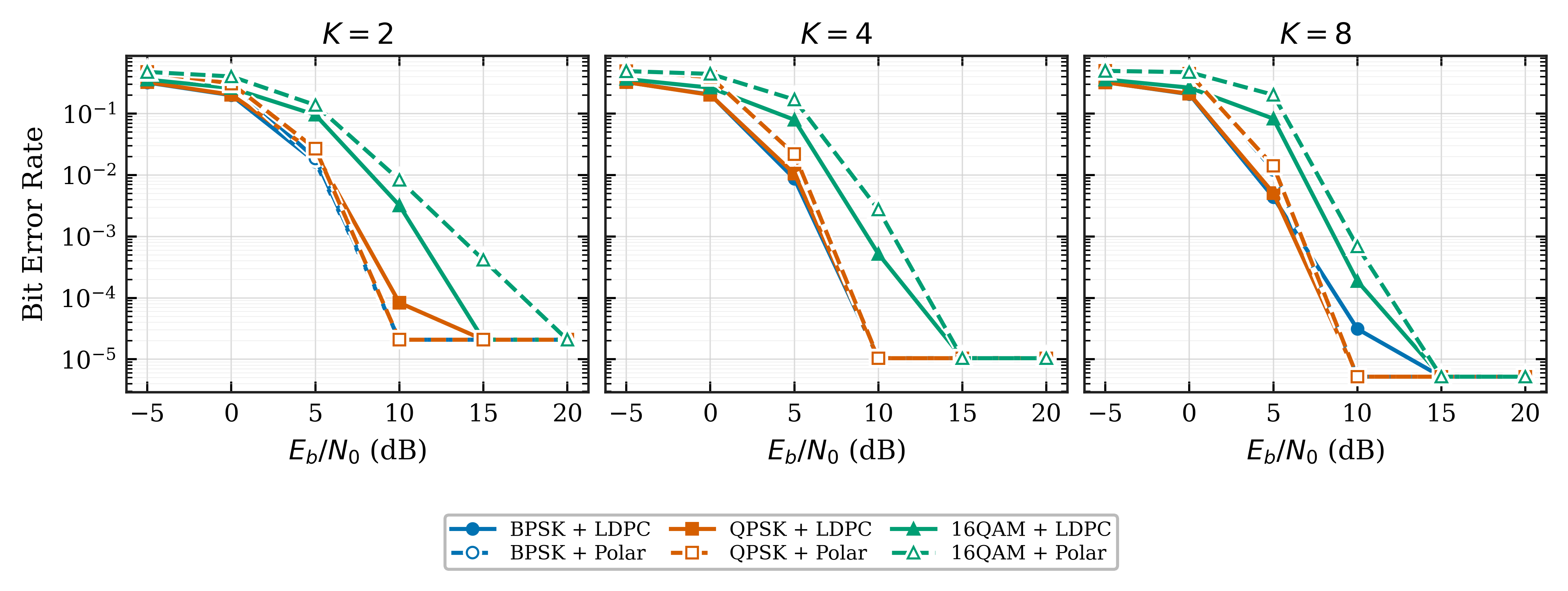}
\caption{Bit error rate versus $E_b/N_0$ over the Rayleigh fading channel for $K=2,4,8$. Relative to AWGN, the transition to low BER occurs at a higher $E_b/N_0$. BPSK and QPSK are more robust than 16QAM at low SNR.}
\label{fig:ber_rayleigh}
\end{figure*}

Figures~\ref{fig:ber_awgn} and \ref{fig:ber_rayleigh} show the expected BER transitions. Under AWGN, BPSK and QPSK reach low BER at smaller $E_b/N_0$ than 16QAM because their constellations have larger decision margins. LDPC and Polar give comparable results, and their relative order depends on the configuration. Under Rayleigh fading, the transition shifts to higher $E_b/N_0$ and becomes less steep because deep fades can corrupt a coded block. The curves then reach the lowest BER resolved by the experiment.

\begin{figure*}[!t]
\centering
\noindent\includegraphics[width=0.70\textwidth]{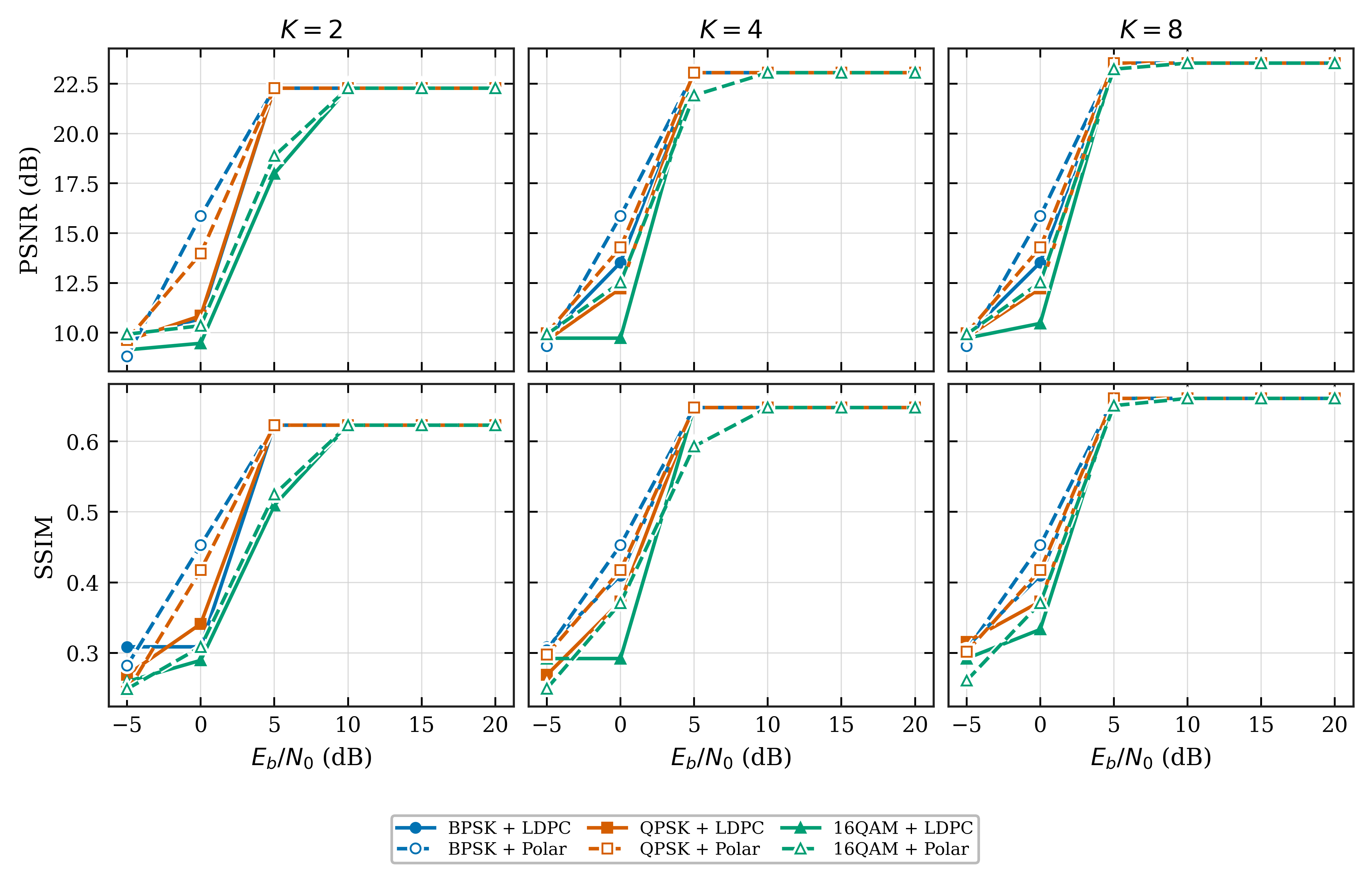}
\caption{End-to-end reconstruction PSNR (top row) and SSIM (bottom row) versus $E_b/N_0$ over the AWGN channel for $K=2,4,8$. Quality rises sharply through the BER waterfall and then saturates at the noiseless reconstruction level once the link becomes essentially error-free, so the plateau is governed by the token budget rather than by the channel or the modulation-and-coding scheme.}
\label{fig:gen_awgn}
\end{figure*}

\begin{figure*}[!t]
\centering
\noindent\includegraphics[width=0.72\textwidth]{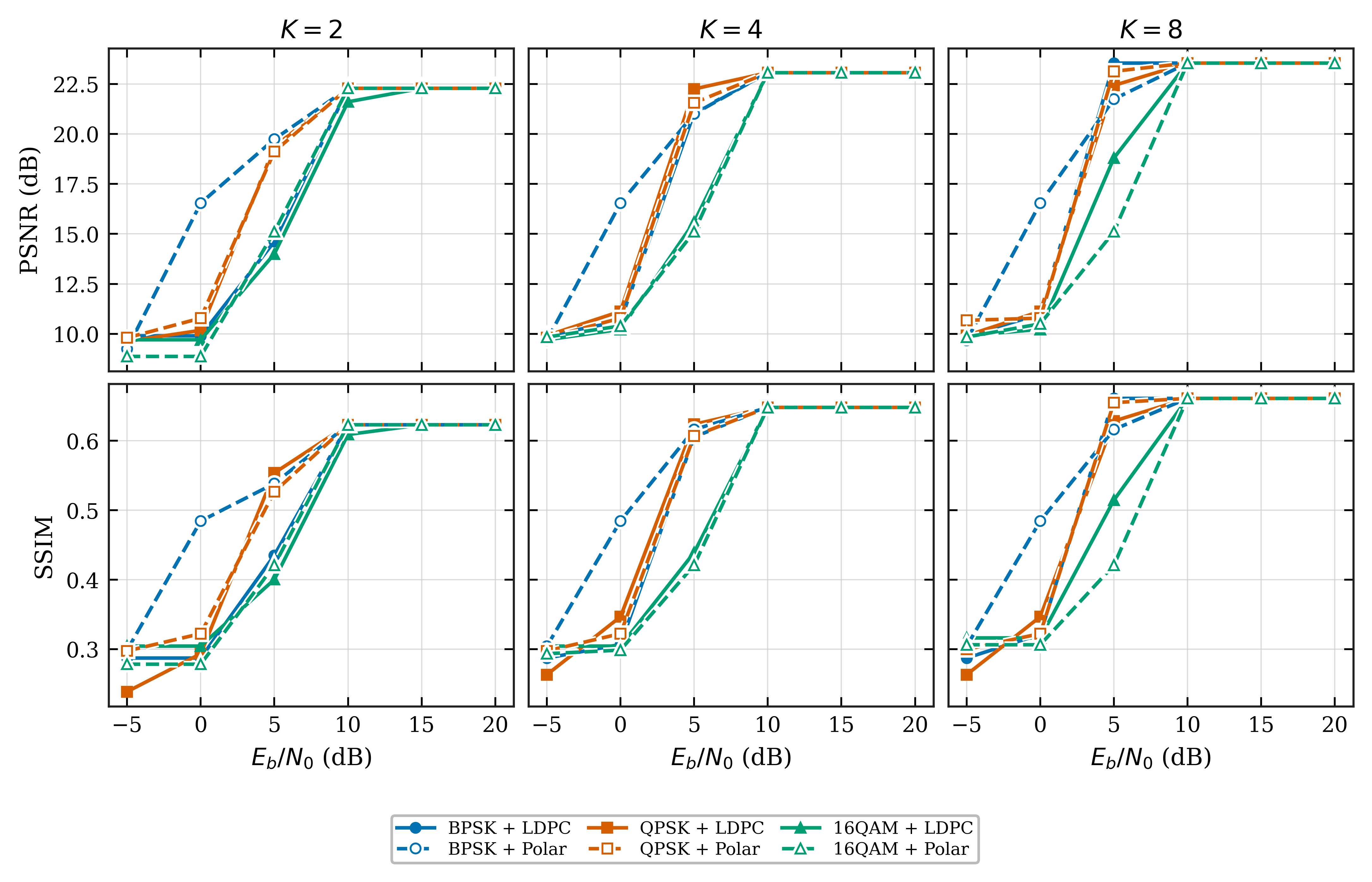}
\caption{End-to-end reconstruction PSNR (top row) and SSIM (bottom row) versus $E_b/N_0$ over the Rayleigh fading channel for $K=2,4,8$. The quality transition occurs at a higher $E_b/N_0$ than in Fig.~\ref{fig:gen_awgn}. Lower-order modulation reaches the plateau earlier than 16QAM. The saturated quality matches the AWGN case.}
\label{fig:gen_rayleigh}
\end{figure*}

Figures~\ref{fig:gen_awgn} and \ref{fig:gen_rayleigh} show the corresponding reconstruction quality. At low $E_b/N_0$, token errors cause poor reconstructions. Once the BER becomes negligible, all modulation-and-coding schemes converge to the same plateau for a fixed $K$. The plateaus agree with Table~\ref{tab:extreme}: they are about 22.3~dB/0.62 SSIM at $K=2$ and 23.9~dB/0.67 SSIM at $K=8$. Thus, the token budget determines the error-free reconstruction level, while the digital link determines the SNR required to reach it.

These results show that the STAC token bitstream can be transmitted through the evaluated digital-link configurations. In an end-to-end deployment, the selector determines the token budget, while the physical layer protects the selected bits. For the fixed budgets evaluated here, once delivery is sufficiently reliable, reconstruction quality is determined by the received prefix.

\section{Limitations}
\label{sec:discussion}

We acknowledge two main limitations of the current work. First, the training pipeline is complex. The three learned components, encoder, selector, and generator, are trained separately with different objectives and schedules. The encoder alone requires two stages with distinct loss functions, and the generator demands a curriculum learning strategy that gradually increases task difficulty. This multi-stage training is more involved than end-to-end approaches such as DeepJSCC, and reproducing the full pipeline requires careful coordination of each component.

Second, the inference latency of the generative reconstruction module remains a bottleneck. As reported in Experiment~4, the flow-matching generator requires approximately 664~ms per image on a modern GPU, corresponding to 15.2$\times$ the MaskGIT latency, and may not meet the latency requirements of real-time applications. The 100-step ODE sampler is the primary source of this cost. Reducing the number of sampling steps, distilling the velocity field, or exploring one-step generators are promising directions for acceleration, but we have not yet evaluated these techniques.

\section{Conclusion}
\label{sec:conclusion}

We presented STAC, a semantic image communication framework based on semantically ordered discrete tokens. DINOv2-aligned semantic encoding and tail-token dropping make short prefixes directly decodable, while the quality-curve selector adapts the transmitted token count to image content and the available payload. For extreme token budgets, the receiver completes only the missing token tail through conditional flow matching in the same codebook space.

STAC provides a variable-length digital representation for low-rate image transmission. It uses generative completion to improve reconstruction under extreme token budgets and switches to direct decoding as more source tokens become available, while avoiding conversion of the image into an intermediate modality.

\bibliographystyle{IEEEtran}
\bibliography{references}

\end{document}